\documentclass[
 reprint,
 amsmath,amssymb,
 aps,
 superscriptaddress,
 nofootinbib,
]{revtex4-2}

 \usepackage[skins,theorems]{tcolorbox}
\tcbset{highlight math style={enhanced,
  colframe=red,colback=white,arc=0pt,boxrule=1pt}}
  \usepackage[bookmarksopen, bookmarksnumbered, bookmarksopenlevel=2]{hyperref}
  \usepackage{tikz}
  \usepackage{tikz-3dplot}
  \usepackage{float}
 \usetikzlibrary{calc}
 \usetikzlibrary{decorations}
 \usepackage[UKenglish]{babel}
 \usepackage[toc,page]{appendix}
 \usepackage{amsmath}
 \usepackage{amssymb}
 \usepackage{graphicx}
 \usepackage{hhline}
 \usepackage[bf]{caption}
 \usepackage{xcolor}
 \usepackage{colortbl}
\usepackage[vcentermath]{youngtab}
\usepackage{geometry}
\usepackage{slashed}
\usepackage{color}
\usepackage{stackrel}
\usepackage{tikz-cd} 
\usepackage{mathtools}
\usepackage{cancel} 
\usepackage{multirow}
\usepackage{caption}
\usepackage[margin=0pt,font=small,labelfont=normalfont,skip=22pt]{subcaption}
\usepackage{empheq}
\usepackage{color,soul}
\usepackage{physics}
\usepackage{amsmath}
\usepackage{tikz}
\usepackage{mathdots}
\usepackage{yhmath}
\usepackage{cancel}
\usepackage{color}
\usepackage{siunitx}
\usepackage{array}
\usepackage{float}
\usepackage{multirow}
\usepackage{amssymb}
\usepackage{gensymb}
\usepackage{tabularx}
\newcolumntype{Y}{>{\centering\arraybackslash}X}
\usepackage{extarrows}
\usepackage{booktabs}
\usetikzlibrary{fadings}
\usetikzlibrary{patterns}
\usetikzlibrary{shadows.blur}
\usetikzlibrary{shapes}

\definecolor{darkgreen}{RGB}{50,150,0}

\newcommand{\MPl}{M_{\rm Pl}}
\usepackage[T1]{fontenc}

\newcommand{\bqa}{\begin{eqnarray}}
\newcommand{\eqa}{\end{eqnarray}}

\usepackage{fontawesome5}
 \newtcbox{\ghbadge}{on line, arc=3pt, colback=gray!12, colframe=gray!40, 
  boxrule=0.5pt, boxsep=0pt, left=4pt, right=4pt, top=2pt, bottom=2pt}
\tcbset{highlight math style={enhanced,
  colframe=red,colback=white,arc=0pt,boxrule=1pt}}
\newenvironment{eqn*}{\begin{equation*}\begin{aligned}}{\end{aligned}\end{equation*}\noindent}
\hypersetup{
    pdftitle={},
    pdfauthor={},
    pdfsubject={}
}
\makeatletter

\newcommand{\pd}{\partial}

\newcommand{\be}{\begin{equation}}
\newcommand{\ee}{\end{equation}}
\newcommand{\beq}{\begin{equation}}
\newcommand{\eeq}{\end{equation}}
\newcommand{\ba}{\begin{aligned}}
\newcommand{\ea}{\end{aligned}}

\newcommand{\bea}{\begin{eqnarray}}
\newcommand{\eea}{\end{eqnarray}}

\newcommand{\cO}{\mathcal{O}}

\newcommand{\cU}{\mathcal{U}}

\newcommand\bi{\begin{itemize}}
\newcommand\ei{\end{itemize}}

\def\unit{{1\kern-.65ex {\rm l}}}
\def\1{{1\kern-.65ex {\rm l}}}

\def\dd{{\mathrm{d}}}

\newcount\hour \newcount\minute
\hour=\time \divide \hour by 60
\minute=\time
\def\now{%
\ifnum \hour<13
  \ifnum \hour=0 \advance \hour by 12 \number\hour:\else \number\hour:\fi%
     \ifnum \minute<10 0\fi%
     \number\minute%
\ A.M.%
\else \advance \hour by -12 \number\hour:%
  \ifnum \minute<10 0\fi%
  \number\minute%
  \ P.M.%
\fi%
}

\def\p@subsection{}
\def\p@subsubsection{}

\makeatother

\begin{document}

\title{The Core-Cusp Problem and the Cascading Dark Matter Tower}

\author{David Fulcher}
\affiliation{Department of Physics and Astronomy,
University of North Carolina at Chapel Hill,
Chapel Hill, NC 27599, USA}

\author{Georges Obied}
\affiliation{Department of Physics and Astronomy,
University of North Carolina at Chapel Hill,
Chapel Hill, NC 27599, USA}

\author{Cumrun Vafa}
\affiliation{Jefferson Physical Laboratory,
Harvard University, Cambridge, MA 02138, USA}

\author{David H. Wu}
\affiliation{Jefferson Physical Laboratory,
Harvard University, Cambridge, MA 02138, USA}

\author{Oliver Zier}
\affiliation{Center for Astrophysics, Harvard \& Smithsonian,
60 Garden Street, Cambridge, MA 02138, USA}

\begin{abstract}
The Dark Dimension scenario unifies the dark sector and predicts that dark matter may consist of a tower of Kaluza--Klein (KK) modes that decay into lighter particles, imparting velocity kicks to the decay products. In this paper, we show that such cascading dark matter can alleviate the core-cusp problem in dwarf galaxies. Since the decay rate of a KK mode of mass $m$ scales as $m^{7/2}$, we find that the present-day dark matter lifetime is $\tau_0 = 7t_0/2 \approx 48\;{\rm Gyr}$, where $t_0$ is the age of the Universe. The resulting velocity kicks flatten the inner density profiles of dark matter halos, producing cores in place of the central cusps characteristic of the Navarro--Frenk--White (NFW) profile for stable cold dark matter. Fitting the rotation curves of seven halos from the LITTLE THINGS catalog, we find that these cored profiles provide a substantially better fit than NFW profiles, with an interpolated best-fit $\Delta\chi^2 = -187$ and a present-day kick velocity of $v_{\rm kick,0} \approx 55 \pm 5\;{\rm km/s}$. The inferred kick velocity yields a prediction for the radius of the Dark Dimension, $R = (11 \pm 3\,\mu{\rm m})\,\beta^{2/3}\delta^{5/3}$, where $\beta$ and $\delta$ are parameters of order unity. This prediction is consistent with theoretical expectations.
\end{abstract}
\date{\today}

\maketitle

\section{Introduction}
\label{sec:intro}

We have overwhelming evidence for the existence of dark matter in our universe. This evidence comes from observational signatures on various scales ranging from the largest scales such as the CMB to small scales such as galaxy rotation curves. Despite this evidence, little is known about the particle nature of dark matter. For most cosmological questions, cold dark matter (CDM) is sufficient to explain observations. From this point of view, dark matter could just be a stable, massive cold non-relativistic particle that interacts only gravitationally with the standard model. Simulations within this paradigm have revealed various discrepancies with observations including puzzles such as the core-cusp problem, the diversity problem and the `too-big-to-fail' puzzle (see e.g.,~\cite{Bullock:2017xww} for a review). These discrepancies between observations and simulations occur only on small scales, and some (or perhaps all) may be resolved by baryonic feedback. Indeed, better modeling of baryonic feedback is known to alleviate some of these issues (see e.g.,~\cite{sales2022baryonic,governato2012cuspy,teyssier2013cusp,Garrison-Kimmel:2013yys,chan2015impact,santos2020baryonic} and references therein). On the other hand, there still remain some discrepancies where baryonic feedback may be less effective. Examples include the discrepancies seen in the smallest dwarf galaxies, where feedback effects are small. This leaves room for the possibility that new dark matter physics is responsible for at least some of these discrepancies. 

Addressing the discrepancies between simulations and observations by introducing new dark sector physics has an old and rich history. The most common modifications include dark matter self-interactions~\cite{Spergel:1999mh,Tulin:2017ara}, fuzzy dark matter~\cite{Hu:2000ke,Hui:2016ltb} candidates, or decaying dark matter~\cite{Sanchez-Salcedo:2003pym,Peter:2010jy} which can alter the evolution of dark matter halos (see also~\cite{Nadler:2026waz} for a recent review). Phenomenological studies of decaying dark matter models typically consider decays of the form $\chi \rightarrow \chi' \gamma_D$ whereby a parent massive particle $\chi$ decays to a slightly less massive (stable) daughter particle $\chi'$, plus dark radiation $\gamma_D$. The relativistic radiation component is assumed to escape the halo and is neglected while the massive daughter particle receives a kick causing the halo to heat up. These models are attractive because the effect of the decays is proportional to the ratio of the kick velocity to the orbital velocity of dark matter, making them most impactful in small structures such as dwarfs while having negligible effects in larger halos and clusters. In most of these studies, the decay rate and kick velocities are treated as phenomenological parameters that would be fixed by data rather than UV physics.

Recently, \cite{Gonzalo:2022jac} proposed a new dark matter candidate, within the Dark Dimension Scenario~\cite{Montero:2022prj}, motivated by arguments from the Swampland program that our universe should contain a light tower of Kaluza-Klein (KK) particles (or other KK towers such as scalars \cite{Vafa:2026ccm}) and that dark matter could be composed of these particles. Dark matter candidates composed of towers of KK particles have also been studied in~\cite{Dienes:2011ja,Dienes:2011sa} in which the stability of each component is balanced against its cosmological abundance so that less stable components have a smaller abundance. In this work, we focus instead on a different feature of tower DM, namely its nearly on-threshold intra-tower decaying cascade, which we refer to as cascading dark matter (CasDM). In the particular realization studied in~\cite{Gonzalo:2022jac}, heavy dark matter particles decay to lighter ones in the tower causing the dark matter to cascade down the tower as the universe evolves. In these cascading scenarios, a natural decay mechanism comes from small violations of KK momentum conservation~\cite{Mohapatra:2003ah} causing the decays to happen almost on-threshold and giving the daughter particles non-relativistic kick velocities. This can heat up halos in a manner similar to the decaying DM candidates described previously. That said, in this model the decay kinematics are different from $\chi \rightarrow \chi' \gamma_D$ and the decay rate and kick velocity are tied to the UV description. In particular they naturally lead to lifetimes of the Hubble scale which is rather unnatural otherwise. In addition they lead to kick velocities on the order of $(1$-$100) \;{\rm km/s}$. Because of this connection, there are natural expected ranges for these parameters, unlike the case for a phenomenological model of decaying dark matter which could appear as fine-tuning.

The dark matter candidate we study has nearly on-threshold decays $\chi\rightarrow dd'$ where $d$ and $d'$ denote the daughter particles.  The daughter particle masses range across the whole tower. For the analytic estimates we consider the simple case $m_d = m_{d'} \approx m_\chi/2$. In matching the cascade to the simulations, we average over the daughter masses. The kinematics are such that both decay products are non-relativistic so we expect the change in rest mass to be small\footnote{In the Fading Dark Sector model~\cite{Agrawal:2019dlm}, we expect that mass to undergo a few percent shift due to overall change in the size of the DD, which is small for the purposes of this paper and we ignore.} although our simulations allow daughter particles to escape from the halo so that halos can lose mass in this way. The cascade continues throughout cosmological history so the daughter particles can themselves decay again into lighter tower states. This feature of the model is different from the common decaying DM candidates considered in the literature and produces a time-dependent decay rate and kick velocity as discussed in~\cite{Gonzalo:2022jac}. The cosmological consequences of these decays have been previously studied on linear scales. 

The effect of these nearly on-threshold decays on linear scales was investigated in~\cite{Obied:2023clp} using a fluid approximation to model how kicks suppress structure formation. The available CMB, BAO, and weak lensing data at the time constrained the present kick velocity to less than about $2.2\times 10^{-4} c \approx 66\;{\rm km/s}$. These kick velocities are within the range expected from UV considerations. The closely related process $\chi \rightarrow \chi'\gamma_D$ has also been studied in the nonlinear regime~\cite{Wang:2014ina} and can reduce subhalo numbers and densities, alleviating the missing satellites and too-big-to-fail problems and found a preference for the kick velocity in the range of $20\sim 40\,\mathrm{km/s}$ with a lifetime comparable to the age of the universe. 

In this work, we describe the effects of cascading dark matter tower in the non-linear regime and explore their effects on the dark matter distribution in dwarf galaxies, including a comparison to observations.
We study the effects of near-threshold decays on dark matter halos with two main goals. First, we aim to understand theoretically how the decays reshape initially cuspy NFW profiles~\cite{Navarro:1996gj,Navarro:1995iw} and second we test whether observed dwarf galaxies prefer the profiles produced by this decaying DM candidate. For the first, we simulate isolated halos with a modified version of \textsc{Arepo-2}~\cite{Weinberger:2019tbd,Zier:2026esu} and complement these simulations with analytic estimates based on new solutions of the coupled Boltzmann equations for the decaying DM. To speed up the simulation process when comparing to data, we also produce a new code called \textsc{SphericalDM} which can evolve spherically symmetric DM halos in the presence of decays. Both numerical and analytic approaches show that decays can flatten initially cuspy halo profiles, consistent with previous studies of decaying DM, which gives us confidence in our simulations. We then turn to the second question and investigate whether the data favor these cored profiles over the cuspy ones. 

To compare the CasDM model to data, we use \textsc{SphericalDM} to fit to available high-resolution dwarf galaxy dark matter profiles from the LITTLE THINGS catalog~\cite{Hunter:2012un,Oh:2015xoa}. For the seven objects we analyze, shown in table~\ref{tab:dwarf}, we find a large improvement in the fit over NFW for each galaxy. At $\tau_0=48\,\mathrm{Gyr}$, our lowest interpolated $\chi^2$ is obtained at $v_{\rm kick,0}=55\,\mathrm{km/s}$. The improvement is due to better modeling of the inner halo, within a  kiloparsec of the center (see figure~\ref{fig:LITTLE THINGS}). We discuss the remaining objects of~\cite{Oh:2015xoa} with more sparse data in section~\ref{sec:DataFitting} and appendix~\ref{app:rotationCurves}. To our knowledge, this is the first determination of properties of decaying dark matter within a tower from fits to a statistical sample of dwarf-galaxy rotation curves. Previous small-scale studies placed bounds on non-tower decaying dark matter lifetimes and kick velocities based on Milky Way satellite counts~\cite{Peter:2010sz,Wang:2014ina} or tried to infer these parameters by studying a small number of galaxies~\cite{Chen:2020udm}. The values we find for our CasDM model are within the expected range based on considerations of UV physics~\cite{Montero:2022prj,Obied:2023clp,Law-Smith:2023czn}. Together with the fact that the cosmology based on DD, realizing the Fading Dark Sector model of~\cite{Agrawal:2019dlm}, has been shown~\cite{Bedroya:2025fwh,Obied:2026flz} to give a good fit to CMB data~\cite{Planck:2018vyg} in conjunction with recent BAO data~\cite{DESI:2025zgx}, the results presented here add further evidence for the DD scenario (see~\cite{Vafa:2026ccm} for a recent review of DD scenario).

This paper is organized as follows. In section~\ref{sec:DDTower}, we review aspects of the DD scenario and how it leads to a candidate of decaying DM tower. We describe the physics that naturally produces a time-dependent lifetime comparable to the age of the universe. In section~\ref{sec:AnalyticEstimates}, we summarize the effects relevant for halo core formation and provide analytic estimates of this process to clarify the physics at play. Within a certain approximation, we derive a new expression for the time-dependence of the halo density profile from a solution to the Boltzmann equation. Then in section~\ref{sec:NumericalMethods}, we turn to using N-body simulations to study the effects of decay more accurately and describe the \textsc{Arepo-2} implementation and theoretical results of the simulations. We then turn to a comparison to data in section~\ref{sec:Data} where we study various objects from the LITTLE THINGS catalog~\cite{Hunter:2012un,Oh:2015xoa} and devise an analysis procedure to obtain estimates of the DM decay rates and kick velocities. Finally, we provide a discussion and conclusion in section~\ref{sec:Discussion}.

\section{Dark Matter Tower}
\label{sec:DDTower}
We start by reviewing the motivation for dark matter composed from a tower of particles and the essential features for our discussion. For more details, we refer the reader to~\cite{Gonzalo:2022jac,Law-Smith:2023czn,Obied:2023clp,Vafa:2024fpx,Vafa:2026ccm}. This dark matter candidate stems from the observation that controlled string theory examples exhibit a pattern summed up in the (A)dS distance conjecture~\cite{Lust:2019zwm} whereby small values of the dark energy density are accompanied by correspondingly light towers of particles. In other words, an explanation of the cosmological constant problem in terms of IR physics of a light tower. In particular, given the smallness of the observed dark energy density in our universe, it was argued that there should exist a light Kaluza--Klein tower with mass scale:
\begin{align}
    m_{\rm KK} \sim \Lambda^{1/4} \sim {\rm meV}.
\end{align}
This tower would be associated to a mesoscopic extra dimension whose length is on the micron scale. Within this picture, the standard model (SM) fields are localized to a 3-brane suspended in this large extra dimension. However, in light of recent supernovae and BAO measurements, one must also introduce to this picture an additional scalar field to allow for the evolution of dark energy (DE) as was already anticipated in~\cite{Agrawal:2019dlm}. In a complete UV realization, this field $\phi$ could be any linear combination of the moduli that set the shape and size of the extra dimensions, including the radion which determines the size of the large fifth dimension. Assuming the dark matter is composed of KK modes, a rolling $\phi$ would be capable of changing the DM mass if it has a component along the radion field. Indeed, fits to cosmological data~\cite{Bedroya:2025fwh,Obied:2026flz} prefer this possibility and show that $\phi$ has only small projection onto the radion direction with $|d\ln m_{\rm KK}/d\phi| \approx 0.05$ in Planck units. From this perspective, $\phi$ is mostly a modulus of the small extra dimensions and it is natural to regard it as the zero mode of a field $\phi(x,y)$ that lives in the bulk 5D spacetime~\cite{Vafa:2026ccm}. In the language of the 4D effective field theory (EFT), there would be a Kaluza-Klein tower associated to $\phi$, whose modes we will refer to as $\phi_n$, in addition to the tower of KK gravitons. 

In the original proposal~\cite{Gonzalo:2022jac}, the DM was composed of the KK graviton tower and the $\phi_n$ tower was absent. In this setting, GeV mass KK gravitons would be produced in the early universe when the temperature was around a GeV and they would cascade to lower masses through intra-tower decays. A recent analysis~\cite{Lee:2026myr,Langhoff:2026wiz} showed that if we restrict to two derivative terms only, KK graviton intra-tower decays are suppressed causing the gravitons to remain around a GeV scale and decay mostly to SM particles, thereby running into experimental constraints from DM decaying to SM particles. This can be alleviated, either by allowing higher derivative terms or by the presence of the $\phi$-tower. Indeed as argued in~\cite{Vafa:2026ccm}, this alleviates the tension since the KK gravitons can readily decay to the lighter $\phi_n$ tower and the dark matter would be converted to the $\phi$-tower. 

This scenario introduces more freedom in the model compared to what was studied in~\cite{Obied:2023clp,Law-Smith:2023czn}. This is because KK violation in the $\phi_n$ sector is not fixed phenomenologically and can be small. Indeed, if $\phi(x,y)$ is sterile and does not couple to SM sector (as is needed for 5-th force bounds in the visible sector) its KK particles could remain at the GeV mass scale without running into bounds from the CMB and astrophysics as studied in~\cite{Law-Smith:2023czn,Hardy:2025ajb} which originate from the decay of the DM to SM particles. Therefore, there is no lower bound on the required KK violation for a sterile $\phi_n$ sector. Alternatively, we may assume some KK violation exists and allows intra-tower $\phi_n$ decays and in that case the phenomenology is similar to the one studied earlier for KK gravitons: the heavy $\phi_n$ KK modes cascade to lighter ones with the rate used in~\cite{Gonzalo:2022jac}. In this case, the upper bounds on KK violation from weak lensing found in~\cite{Obied:2023clp} translate directly to bounds on the decays of $\phi_n$. Indeed, for the purposes of cosmology, observables are insensitive to whether the DM is composed from the KK tower of $\phi$ or the graviton.\footnote{An additional possibility could be the presence of many towers as studied in~\cite{Langhoff:2026qqg}, which can also reduce the number of heavy KK gravitons and therefore also weaken astrophysical bounds from graviton decays to the SM.} 

In this article, we will study the case where DM is composed of KK gravitons (with suitable higher derivative terms) or $\phi_n$~\cite{Vafa:2026ccm} and assume KK violation allows for intra-tower decays along the lines of~\cite{Gonzalo:2022jac,Vafa:2026ccm}. If we denote by $\delta$ the maximum allowed KK number violation, and by $\beta$ the amplitude of this violation, we find for the rate of intra-tower decays:
\begin{align}
    \Gamma(\phi_n\rightarrow \phi_m\phi_l) \propto \beta^2 \delta^{3/2} n^{7/2} \frac{m_{\rm KK}^3}{\MPl^2}\,.
\end{align}
It is easy to deduce the parametric mass dependence in the above equation. There are three contributions that depend on the mass of the parent particle: the first is the rate of decay mediated by a gravitational strength coupling, the second factor is the number of possible decay channels for a particle of mass $m = n m_{\rm KK}$ and the final contribution is the phase space volume which is proportional to the velocity of the daughter particles. Putting all these together, we get that $\Gamma \propto m^{7/2}$ where $m$ denotes the mass of the parent particle. From this decay rate, we can deduce the mean mass of the DM at time $t$, denoted by $m_{\rm DM}(t)$, which satisfies $\Gamma t \sim 1$ giving:
\begin{align}
    \label{eq:mDM}
    m_{\rm DM} \approx \frac12 \left(\frac{m_{\rm KK}\MPl^4}{\beta^4 \delta^3}\right)^{1/7}\frac{1}{t^{2/7}}\,,
\end{align}
where the prefactor is determined by simulations as in~\cite{Gonzalo:2022jac,Obied:2023clp} and has a weak dependence on the parameters of the model such as $\beta$ and $\delta$. Since every decay releases a constant amount of kinetic energy set by the KK violation $\delta$, the non-relativistic kick velocity inherits a time dependence from $m_{\rm DM}(t)$, namely:
\begin{align}
\label{eq:v time}
    v_{\rm kick}(t) \approx \sqrt{\frac{2\delta m_{\rm KK}}{m_{\rm DM}}} \propto t^{1/7}\sim 10^{-4}c\,.
\end{align}
where for the last equality we take $\delta \sim \mathcal{O}(1)$ and use the $m_{\rm DM}$ today.  Only the kick velocity and the decay rate are important for the phenomenology we study and we parametrize their effects by $v_{k0}$ and $\Gamma_0$, i.e., their respective values today. The values of these parameters follow from the structure of our model. 

Despite the apparent freedom we have to choose $\Gamma_0$, the decay rate is not a free parameter in the usual sense since the cascading decays set the lifetime of the dark matter to be always of order the age of the universe. This happens because heavier states decay faster and the remaining dark matter population at any time $t$ is made of particles that have not yet had time to decay, i.e., $\Gamma t \sim 1$. This in particular holds today, so that the dark matter particles today have a lifetime comparable to the age of the universe. This is unlike typical phenomenological models where the dark matter lifetime has to be tuned by hand to match the age of the universe. If we denote the number average of dark matter mass by $\tilde{m}$ we have:
\begin{align}
\label{eq:number average}
    \frac{d\ln \tilde{m}}{dt} \approx -\Gamma= -\frac{2}{7t}\,,
\end{align}
so that the lifetime is $\tau =1/\Gamma = 7 t/2 $. The approximation arises as the total DM mass is approximately conserved during cascading decays.
The present-day averaged lifetime is $\tau_0 =7t_0/2 = 48\ \mathrm{Gyr}$. This is the number averaged lifetime.

Similar comments apply to the kick velocity which is not a free parameter in the usual sense but is constrained by the ratio of the dark matter mass and the KK scale as shown in~\eqref{eq:v time}. Our model therefore predicts a dark matter lifetime and kick velocity up to order one numbers and we view $v_{\rm kick, 0}$ as capturing these order one variations around the natural predicted values. 

Before proceeding, we comment on three effects that this analysis leaves out because they are subdominant. The first is the mass loss due to the decays. We are considering near-threshold decays with $\chi \rightarrow dd$ with $m_d = (m-\delta m)/2$ and $\delta m \ll m$. This decay gives the daughter particles an average kinetic energy:
\begin{align}
    \langle \Delta E_k\rangle = \frac12 m v_{\rm kick}^2 = \delta m\,,
\end{align}
which will ultimately cause changes in the halo potential $\Phi$ on the order of
\begin{align}
    \left. \frac{\Delta \Phi}{\Phi}\right|_{\rm kicks} \sim \frac{v_{\rm kick}^2}{v_o^2}\,,
\end{align}
where $v_o$ is the orbital velocity. Additionally, the mass lost will also cause a fractional change in the halo potential on the order of:
\begin{align}
    \left. \frac{\Delta \Phi}{\Phi}\right|_{\text{mass loss}} \sim \frac{\delta m}{m} \sim v_{\rm kick}^2\,. 
\end{align}
Taking the ratio, we see that the effect of mass loss is suppressed by $v_o^2 \approx 10^{-8}$ for the dwarf galaxies of interest and therefore mass losses are unimportant for studying coring effects in this model. We note in passing that the phenomenological models with $\chi \rightarrow \chi' \gamma_D$ have a kick velocity that scales linearly with $\Delta m/m$ unlike in our case where it scales with the square root of $\delta m/m$. 

We now turn to the second effect which is the slow drift of the DM mass as was found in~\cite{Bedroya:2025fwh} in light of the recent supernovae and BAO measurements~\cite{DESI:2025zgx,DES:2025sig,Hoyt:2026fve,Rubin:2026qdt}. In~\cite{Bedroya:2025fwh}, it was found that the DM mass experiences a fractional change at the level $1 - 2 \%$ throughout the period for which we track the evolution of the halo. This change in the DM mass affects all particles in the halo in the same way, and it occurs on Hubble timescales so it is much slower than the halo dynamical time. As such, the change in mass is adiabatic and the halo remains virialized. This slow change in mass affects the orbital radii and velocities but it does not qualitatively change the shape of the density profile. For instance, the halo will not develop a core because of this uniform drift in particle masses. Moreover, we note that the kick velocity, being proportional to $\sqrt{\delta m /m}$, is unaffected by the slowly changing DM mass. As we have seen above, the effects of interest are related to the coring of the halo and these are controlled by $(v_{\rm kick}/v_o)^2$. A small change in $v_o$ with the DM mass drift is therefore degenerate with a choice of the kick velocity which we will vary in the fits below anyways. This degeneracy is not exact because the time-dependence of $v_{\rm kick}$ does not match the time-dependence of $v_o$ due to the changing DM mass. For our purposes, we are interested in percent-level changes in the DM mass and for such changes the partial degeneracy is sufficient. 

Finally, we consider the effect of the coupling between the dark matter and the zero mode $\phi_0$. Since $\phi_0$ has a Hubble-scale mass, it mediates a fifth force in the dark sector whose strength is about $0.5\%$ the strength of gravity. Despite the automatic presence of a chameleon mechanism that could screen this force within halos, the screening is not relevant for us because the mediator field $\phi$ is unable to reach its minimum within the halo because of large contributions from its gradient energy~\cite{Hu:2007nk,Khoury:2013yya}. For the DM in a halo this additional force does not introduce an additional scale and therefore cannot change the shape of the halo profile. It could rescale the size of the halo for instance but since we are ultimately interested in matching a coring effect to data, we will be fitting halo sizes and this small shift in halo parameters can be neglected. With this discussion out of the way, we now proceed to study the effect of DM decays on the formation of halo cores.

\section{Analytic Estimates and Expectations}
\label{sec:AnalyticEstimates}
In this section, we estimate the effects of DM decays and how they reshape the DM halo, especially at small radii. The goal of this section is to introduce the important scales of the problem and outline their interplay so one has an intuitive explanation of the numerical results presented in the following sections. After setting notation in section~\ref{sec:AnalyticSetup}, we provide a simple argument for halo coring based on the displacement of decay products in section~\ref{sec:AnalyticCoring}. Then, in section~\ref{sec:AnalyticBoltzmann}, we turn to a more precise calculation by writing the exact Boltzmann equations and solving them within certain approximations. 

\subsection{Setup}
\label{sec:AnalyticSetup}
We study an isolated halo with an initial Navarro--Frenk--White (NFW) density profile~\cite{Navarro:1996gj} given by: 
\begin{equation}
\label{eq:NFW profile}
    \rho_{\rm NFW}(r)=\frac{\rho_s}{\left(\frac{r}{r_s}\right)\left(1+\frac{r}{r_s}\right)^2}\,.
\end{equation}
where $\rho_s$ is the density parameter and $r_s$ is the scale radius\footnote{In the simulations of section~\ref{sec:NumericalResults} and~\ref{sec:Data}, we will use the setup of~\cite{Tran:2024vxy}. In particular, for radius $r<r_{200}$, the density profile is the above NFW profile but for $r>r_{200}$ we include an exponential cutoff as described in section~\ref{sec:NumericalResults}}. 
 The adoption of an initial NFW profile is motivated by the relative importance of decay-induced heating and gravitational binding during halo formation. During matter domination, at fixed halo mass, the dynamical time scales as \(t_{\rm dyn}\propto t\), while the virial velocity scales as \(v_{\rm vir}\propto t^{-1/3}\). Consequently, the fractional energy injected by decays over a dynamical time scales as
 \[
 \frac{\Delta E_{\rm kick}}{E_{\rm vir}}
\sim\frac{t_{\rm dyn}}{\tau}
 \frac{v_{\rm kick}^2}{v_{\rm vir}^2}
 \propto t^{20/21}.
 \]
 Thus, the relative importance of decay-induced heating decreases approximately linearly with cosmic time towards earlier epochs. This motivates our choice of an initial NFW profile. We have furthermore verified numerically that initializing our simulations at earlier times has a negligible effect on the resulting present-day halo profiles.  We leave a more detailed investigation of possible deviations from standard halo formation for future work. 

The gravitational potential of the halo follows from the Poisson equation:
\begin{align}
    \label{eq:PhiPoissonEquation}
    \nabla^2 \Phi_{\rm NFW} = 4\pi G \rho_{\rm NFW}\,.
\end{align}
which simplifies for the spherically symmetric profile to:
\begin{align}
    \label{eq:PhiEnclosedMass}
    \frac{d\Phi}{dr} = \frac{G M(<r)}{r^2}, \qquad M(<r) = 4\pi\int_0^r \rho\, r'^2\, dr'\,.
\end{align}
Solving this differential equation gives the explicit form of $\Phi_{\rm NFW}$:
\begin{align}
    \Phi_{\rm NFW}(r) = -4\pi G\rho_s r_s^2\,\frac{r_s}{r}\ln\left(1 + \frac{r}{r_s}\right)\,,
\end{align}
where we note that $\Phi(0) =-4\pi G\rho_s r_s^2$. 

Since the effect of the decays are most important at small radii and that is the region we will be interested in, we work in the limit $r \ll r_s$ where the formulas above simplify further:
\begin{align}
    \rho\approx \frac{\rho_s r_s}{r}\qquad ;  \qquad \Phi(r) \approx \Phi(0) + \kappa r\,,
\end{align}
where we defined $\kappa \equiv 2\pi G \rho_s r_s$ which is the constant gravitational acceleration due to the enclosed mass $M(<r) \approx 2\pi \rho_s r_s r^2$. In this approximation, the orbital circular velocity is given by $v_o^2 \approx \kappa r$. Additionally, we define:
\begin{align}
    \varepsilon \equiv E - \Phi(0) = \frac12v^2 + \Phi(r) - \Phi(0)\,,
\end{align}
which is the energy per unit mass above the zero of the potential. 

In addition to the small radius $r\ll r_s$ simplifications above, in this section we further simplify the decay process by assuming that the kick velocity and the decay rate are independent of time. This is unlike the model we study where, as described in section~\ref{sec:DDTower}, these quantities have a characteristic time-dependence (see for example~\eqref{eq:v time}). We test this assumption in simulations and confirm that the time dependence does not qualitatively change our results. Since in this section we are only after qualitative estimates to build an intuitive understanding of the physics, it is safe to ignore the time dependence in the decay processes.

\subsection{Coring from particle displacements}
\label{sec:AnalyticCoring}
We start by considering the decay of one particle and obtain an estimate of the coring from the displacement of its decay products. The physical consequence of the cusp relations derived above is that the size of an orbit is proportional to its energy above the minimum of the potential $\varepsilon$. For a particle with this energy, its maximum distance from the origin is:
\begin{align}
    r_{\rm max} \approx \frac{\varepsilon}{\kappa}
\end{align}
where the prefactor varies between $2/3$ and $1$ depending on the angular momentum carried by the particle. We will neglect this factor in what follows. 

Each decay injects energy into the orbiting dark matter particles. The specific energy injection, i.e., energy injection per unit mass, associated to a decay is given by:
\begin{equation}
    \langle\Delta E\rangle = \frac12 v_{\rm kick}^2\,,
\end{equation}
where the average is taken over kick directions. This gives a fractional heating:
\begin{equation}
    \frac{\langle\Delta E\rangle}{\varepsilon}\sim \bigg(\frac{v_{\rm kick}}{v_o(r)}\bigg)^2\propto r^{-1}
\end{equation}
This ratio diverges at small $r$ indicating that the effect is largest near the center of the halo and that it is present for any $v_{\rm kick}$ no matter how small. This injection of energy affects the density profile and we estimate this effect by translating this energy gain into a change of the particle orbit. 

Given this extra energy, a massive daughter particle will move to a higher orbit. We call the shift in the orbit's turning point $\Delta r$ and this shift is such that $\kappa \Delta r$ is proportional to the injected energy: 
\begin{equation}
    \label{eq:radialDrift}
    \langle\Delta r\rangle\approx \frac{v_{\rm kick}^2}{2\kappa}\,,\qquad \frac{\langle\Delta r\rangle}{r}\approx \frac12 \bigg(\frac{v_{\rm kick}}{v_o(r)}\bigg)^2\,.
\end{equation}
Thus, for regions where $v_{\rm kick}\gtrsim v_o(r)$, the decay produces large changes to particle orbits but when $v_{\rm kick}\ll v_o(r)$ the changes are small perturbations to the existing orbits.

Since every daughter particle is pushed out by the same distance $\Delta r$, we can model the decayed population by smearing the NFW inner profile over a sphere of radius $\Delta r$, i.e., we replace the particle by a thin shell whose radius is $\Delta r$. Summing up the contributions of all particles, the density of the decayed particle population at $\mathbf{r}$ becomes the average of the original density profile over a sphere of radius $\Delta r$ centered at $\mathbf{r}$:
\begin{align}
    \label{eq:rhoDecayCoring}
    \rho_{\rm decay}(r)&=\frac{1}{4\pi} \int \rho_{\rm NFW}(|\mathbf{r}-\Delta r \hat{n}|)\sin\theta\dd\theta\dd\phi\nonumber\\
    &=\frac{\rho_sr_s}{\mathrm{max}(r,\Delta r)}\,.
\end{align}

After all particles have decayed, the above expression gives an estimate of the halo density profile and clearly shows the formation of a core. In particular, when $r>\Delta r$, the inner slope remains $\dd\ln\rho/\dd\ln r=-1$ while it vanishes for $r<\Delta r$. This is the core of the halo. In general, when a fraction $x$ of the particles have decayed, we should expect a density profile that is the sum of the decayed and undecayed populations:
\begin{align}
    \label{eq:rhoCoring}
    \rho(r) = \rho_s r_s \left[\frac{1-x}{r} + \frac{x}{\mathrm{max}(r,\Delta r)}\right].
\end{align}
We will further refine this expression in section~\ref{sec:AnalyticBoltzmann}.

In deriving equations~\eqref{eq:radialDrift}-\eqref{eq:rhoCoring}, we assumed that the decays reshuffle particles only within the inner cusp which requires $\Delta r \ll r_s$. Let us quantify this condition more precisely by comparing the kick velocity to $v_{\rm max}$, the maximum circular velocity of the halo. For an NFW halo, the circular velocity is given by:
\begin{align}
    v_o^2(r) = \frac{4\pi G\rho_s r_s^3}{r}\left[\ln\left(1 + \frac{r}{r_s}\right) - \frac{r/r_s}{1 + r/r_s}\right]
\end{align}
and its maximum is reached at $r \approx 2.16 r_s$ where $v_{\rm max}^2 \approx 0.216 \times 2 \kappa r_s$. Expressed in terms of the maximum circular velocity, we have:
\begin{align}
    \frac{\Delta r}{r_s} \approx 0.22 \left(\frac{v_{\rm kick}}{v_{\rm max}}\right)^2
\end{align}
so the condition $\Delta r \ll r_s$ is equivalent to $v_{\rm kick} \lesssim v_{\rm max}$ and equations~\eqref{eq:radialDrift}-\eqref{eq:rhoCoring} above hold for kick velocities in this regime. For larger kick velocities the daughter particles are no longer confined to the cusp.

Finally, we comment briefly on kick velocities that exceed $v_{\rm max}$ since this is not the regime of interest for our current study. For this, we need to introduce another velocity scale which is the escape velocity. This quantity depends on the radius but for our purposes it will be sufficient to consider $v_{\rm esc} \equiv v_{\rm esc}(0) \approx 3 v_{\rm max}$. For kick velocities in the range $v_{\rm max} \lesssim v_{\rm kick} \lesssim v_{\rm esc}$, the excursion $\Delta r$ becomes larger than $r_s$ and the daughter particles are moved into the outer regions of the halo but remain bound. On the other hand, in the extreme regime where $v_{\rm kick}\gg v_{\rm esc}$, the particles escape from the halo and the density profile simply rescales with time. Hence, the inner profile of the NFW halo remains proportional to $r^{-1}$. We will not consider this limit in this work.

\subsection{Estimates from solutions to the Boltzmann equations}
\label{sec:AnalyticBoltzmann}

The analytic estimates of the previous section pin down the scale of the core formed due to DM decays. However, they leave out several features such as the effects of the spread in the kick direction and the shape of the density profile. To study these effects, we proceed with a treatment of the Boltzmann system governing the evolution of the parent and daughter distribution functions and capturing the $\chi \rightarrow dd$ decays. We will adopt the same approximations as in the previous section, namely a time-independent decay rate and kick velocity and a single generation of decays. The detailed discussion of this treatment is given in appendices~\ref{app:coreFormation} and~\ref{app:kernel} but we present here the main ideas. 

The first step is to note that the parent and daughter distribution function obey a Boltzmann system of coupled differential equations given by:
\begin{align}
&\frac{\partial f_\chi}{\partial t} + \mathbf v\cdot\nabla_xf_\chi - \nabla\Phi\cdot\nabla_vf_\chi = -\Gamma f_\chi \\
&\frac{\partial f_d}{\partial t} + \mathbf v\cdot\nabla_xf_d - \nabla\Phi\cdot\nabla_vf_d = \nonumber \\ 
&\qquad \qquad 2\Gamma\int\frac{d\Omega_n}{4\pi}\,f_\chi(\mathbf x,\mathbf v - v_{\rm kick}\hat n,t).
\end{align}
This system describes the decay of parent $\chi$ particles at a rate $\Gamma$ and the corresponding production of daughter particles with velocities $\mathbf{v} \pm v_{\rm kick} \hat{n}$ suitably averaged over kick directions. The above equations have to be augmented with a Poisson equation for the gravitational potential $\Phi$ to obtain a closed system. 

We note that the halos we are studying have orbits that are fast compared to the timescale $\Gamma^{-1}$ which sets the evolution of the density profile and gravitational potential $\Phi$. As such, we can average over these fast motions by rewriting the problem in terms of variables conserved along the orbits, namely energy and angular momentum. Here we make an assumption for the parent distribution, and an approximation for the daughters, and take the distribution functions to depend only on energy (see appendix~\ref{app:coreFormation} for more details). The above system can be recast in terms of the number of particles on each energy shell (i.e., a one-dimensional problem) and the decays can move particles between these shells. In the limit that the potential is held fixed, this problem can be solved in closed form. 

Focusing on the cusp region of the NFW profile, the relevant initial distribution function of the parent particles is $f(\varepsilon) \propto \varepsilon^{-5/2}$. The fact that this leads to a $1/r$ divergence in the density profile can be easily seen by examining the expression:
\begin{align}
    \label{eq:rhofromf}
    \rho(r) = 4\pi\sqrt2\int_{\kappa r}^\infty d\varepsilon\;f(\varepsilon)\,\sqrt{\varepsilon - \kappa r}.
\end{align}
at $r=0$. The divergence at the center of the halo is therefore related to the divergence of $f(\varepsilon)$ at small $\varepsilon$. The decays remove this divergence so that particles with initial $\varepsilon \approx 0$ eventually end up with $\varepsilon \sim v_{\rm kick}^2/2$. This renders the distribution function of the daughters finite at $r=0$ which corresponds to a cored halo profile. The existence of the core can again be seen by inspecting equation~\eqref{eq:rhofromf}. For a non-divergent $f(\varepsilon)$, we obtain a finite $\rho(0)$ with a finite $d\rho/dr$. As such, the logarithmic slope $d\ln\rho/d\ln r$ vanishes in the limit $r \rightarrow 0$ which is the core. 

In fact, as mentioned previously, if we assume a constant gravitational potential $\Phi$ we can solve for the evolution of the density profile in closed form. This gives:
\begin{align}
    \label{eq:rhofixedPhi}
    \rho^{\text{fixed $\Phi$}}(r,t) = \rho_s\,\frac{r_s}{r}\left[1 - x\,\frac{2\Delta r}{9r}\left(1-\left(1-\frac{r}{\Delta r}\right)_+^{9/2}\right)\right]
\end{align}
where we measure time using $x \equiv 1 - e^{-\Gamma t}$ which denotes the fraction of decayed particles. The notation $(\cdot)_+$ indicates that parenthesis should be set to zero if the enclosed quantity is negative. In the limit $r \ll \Delta r$, we have:
\begin{align}
    \rho \approx \rho_s r_s \left[\frac{(1-x)}{r} + \frac74 \frac{x}{\Delta r}\right ]
\end{align}
which has the same form as equation~\eqref{eq:rhoCoring} but with a different normalization for the core density. For this solution, a crucial approximation was that the potential is held fixed. 

The approximation of a fixed potential is only accurate to within order one factors at small radii since an order one fraction of the particles at small radii is rearranged by the decays. That said, the problem with the evolving potential does not have a closed-form solution and it must be solved numerically. Intuitively, we expect the back-reaction of the potential to cause the halo to core faster and this is indeed what we observe in simulations. These analytic estimates therefore provide an understanding of the mechanism of core formation and its scaling, i.e., having a radius proportional to
\begin{align}
    \Delta r \propto r_s \left(\frac{v_{\rm kick}}{v_{\rm max}}\right)^2.
\end{align}
By comparison with simulations, which include the time-dependent decay rate and kick velocity, we verified that the analytic estimate in~\eqref{eq:rhofixedPhi} captures the core size (i.e., the shape of the inner halo profile) to within 20$\%$ accuracy but the normalization is only accurate to within a factor of 5. See figure~\ref{fig:AnalyticEstimate}. The large error in the normalization is expected because the evolution of $\Phi$ allows particles to move to higher orbits further lowering the gravitational potential and creating a positive feedback loop. Following this analytic understanding of the coring mechanism, we now turn to numerical simulations to obtain accurate profiles which can be eventually compared to data.

\section{Numerical methods}
\label{sec:NumericalMethods}
\subsection{Implementation}
\label{sec:NumericalImplementation}

To implement the aforementioned decaying DM, we make suitable modifications to the $N$-body simulation code \textsc{Arepo-2} \cite{Weinberger:2019tbd,Zier:2026esu,Rosenlyst:2026koq}. The simulation begins by specifying the positions $x_i$, the velocities $v_i$, and the masses $m_i$ of $N$ particles. The code then proceeds to split the simulation volume among MPI ranks using a Peano--Hilbert space-filling curve and builds a hierarchical gravitational oct-tree. 
As it is computationally expensive to evaluate the gravitational force between all pairs $(i,j)$ as that grows as $\cO(N^2)$, the gravitational tree distinguishes particles that are nearby from those that are further away by \textsc{Arepo}'s relative opening criterion: a node of mass $M$ and side length $L_{\rm node}$ at distance $d$ is opened if $G M L_{\rm node}^2 / d^4 > \alpha |\mathbf{a}_i|$, where $|\mathbf{a}_i|$ is the particle's acceleration from the previous step and $\alpha = 0.0025$~\cite{Weinberger:2019tbd}; the geometric Barnes--Hut criterion $L_{\rm node}>d\,\vartheta_{\rm opening}$ with $\vartheta_{\rm opening}=0.7$ is used only for the very first force calculation~\cite{Barnes:1986nb,Weinberger:2019tbd}. The gravitational force contribution from distant clumps of dark matter can then be approximated by their monopole moments.  
In the present analysis, we will consider DM-only simulations such that the force experienced by each particle can be approximated by
\begin{equation}
    \label{eq:ArepoForce}
    \mathbf{f}_i=-G\sum_{j\neq i}m_im_j\mathbf{F}_{\rm soft}(\mathbf{x}_i-\mathbf{x}_j,\epsilon)\,,
\end{equation}
where $\mathbf{F}_{\rm soft}$ denotes the softened force law and $\epsilon$ the softening length, such that the Newtonian $1/r^2$ below $\epsilon$ smoothly tends to zero as $r\to 0$. Consequently, the local gravitational time-stepping is determined by $\Delta t_i\leq \sqrt{2\eta\epsilon/|\mathbf{a}_i|}$ where $\eta$ is a dimensionless accuracy parameter. The softening length is determined in relation to the particle mass $m$ resolution, $\epsilon\sim m^{1/3}$ (for a fixed density of particles). Then, \textsc{Arepo-2} time evolves each particle by a leapfrog kick-drift-kick process where a gravity kick updates velocities from calculated gravitational acceleration and the drift updates position from velocities. 

After the gravitational time-stepping is complete for an individual particle, the decaying module is activated. The cascading/decaying mechanism is specified by two parameters in the simulation: $\tau_0^{\rm sim}=1/\Gamma_0^{\rm sim}$, denoting the simulated present-day decay rate, and $v_{\rm kick,0}$, denoting the present-day recoil kick speed. With these specified, the probability of a simulated dark matter particle to decay is computed as 
\begin{equation}
    p_i=1-\bigg[\frac{t_i+\Delta t_i}{t_i}\bigg]^{-\Gamma_0^{\rm sim}t_0}\,,
\end{equation}
where the previous time integration step spanned $[t_i,t_i+\Delta t_i]$. From a uniform draw $u\in \cU[0,1]$, the particle decays if $u \leq p_i$. We further determine the evaluation time as $t_e=t_i[(t_i+\Delta t_i)/t_i]^{u'}$ where $u'\in \cU[0,1]$. Then, the dark matter particle $i$ receives a kick velocity with magnitude determined by $v_{\rm kick}=v_{\rm  kick,0}(t_e/t_0)^{1/7}$ and direction determined by the nearest neighbor. To conserve momentum, each decay is accompanied by a recoil of the nearest neighbor of the decaying dark matter particle. To find this nearest neighbor particle, we first search within the local MPI rank via the k-d tree to find the best candidate with distance $|r_{\rm min}|$. Then, we send a query to every remote MPI rank whose axis-aligned bounding box has a minimum possible distance to particle $i$ with $|d_{\rm min}|\leq |r_{\rm min}|$. In particular, this process is analogous to established algorithms used in the \textsc{sidm} module of \textsc{Arepo-2}~\cite{Zier:2026esu}. Namely, within each remote MPI rank, the minimum distance is then computed along the k-d tree locally such that we arrive at the global nearest neighbor. Upon this identification, the recoil velocity is assigned as
\begin{equation}
    \Delta \mathbf{v}_i=v_{\rm kick}^{\rm sim}(t)\hat{\mathbf{n}}\,,\qquad \Delta \mathbf{v}_j=-\frac{m_i}{m_j}\Delta \mathbf{v}_i\,.
\end{equation}
As the time-dependence of $v_{\rm kick}(t)$ is specified in \eqref{eq:v time}, we only need to specify $v_{\rm kick,0}$ which is the recoil velocity at present day.\footnote{As mentioned in the introduction, this is different from all the known implementations of decaying dark matter studied in the non-linear regime, such as that implemented in \textsc{Gadget}~\cite{Peter:2010jy,Wang:2014ina} and more recently in \textsc{Arepo-2}~\cite{Rosenlyst:2026koq}, where the primary feature of DM is decaying into a lighter (stable) daughter particle. Hence, in those cases, the nearest neighbor search is not necessary and the decay direction is randomly sampled in all directions.}

When fitting to observational data such as those in the LITTLE THINGS catalog, we are primarily interested in the radial behavior of either the rotation curves or density profiles of the simulated systems. Hence, we introduce a simplified version of the above N-body code where we perform only spherical gravitational integrations, which we refer to as \textsc{SphericalDM}. This will greatly speed up the simulation process which is necessary when we optimize the initial condition given a fixed choice of $(v_{\rm kick,0},\tau_0)$.
Instead of constructing the gravitational tree as in \textsc{Arepo}, we assign each particle to a radial bin $[R_b,R_{b+1}]$ such that the enclosed mass at a given radius $r_i\in[R_b, R_{b+1}]$ relevant for the gravitational force acting on the particle $p_i$ with $m_i$ is
\begin{equation}
    \label{eq:SphericalDMMass}
    M_i(<r_i)=\sum_{r_j<R_b}M_j+\frac{(M_b-m_i)(r_i^3-R_b^3)}{R_{b+1}^3-R_b^3}\,.
\end{equation}
Applying \eqref{eq:PhiEnclosedMass}, the acceleration of each particle then follows directly from $M_i(<r_i)$ as
\begin{equation}
    \label{eq:SphericalDMAcc}
    \mathbf{a}_i=-\frac{G M_i(<r_i)}{r_i^3}\,\mathbf{x}_i\,,
\end{equation}
such that we need not compute the gravitational potential. The radial bins are logarithmically spaced up to $1000\,r_{200}$ and remain fixed, while the mass within each bin is recomputed from the particle positions at every time step to account for the redistribution of DM. Since assigning particles to bins and summing their masses require only a fixed number of operations per particle, each gravitational force evaluation scales as $\cO(N)$ instead of the typical $\cO(N\log N)$ for a gravitational tree \cite{Barnes:1986nb}. We evolve the positions and velocities using the same leapfrog kick-drift-kick process as in \textsc{Arepo-2} but with a single global time step $\Delta t$ for all particles. Each kick spans $\Delta t/2$ and the drift $\Delta t$, with the bin masses and accelerations recomputed at the new positions between the drift and the second kick, after which decays are applied.

In the absence of the k-d tree in \textsc{SphericalDM}, it becomes numerically expensive to find the global nearest-neighbor particle. Instead, the recoil partner is chosen randomly within a thin spherical shell as the present particle, where the width of this shell is comparable to the softening length in \textsc{Arepo}. Then, with the full six-dimensional phase space $(\mathbf{x},\mathbf{v})$ of each simulated dark matter particle retained, the pair-wise decay proceeds in an identical fashion as previously described, with the added feature of randomly chosen repulsive or attractive recoil for each decay event. Hence, during each decay process, both linear and angular momentum is preserved. Although the kick directions of the simulated dark matter particle are not locally isotropic, the implementation preserves the energy injection rate. For an isotropic velocity distribution (as is our initial conditions), the angle between the particle velocity and kick velocity has the same probability distribution as that of isotropically sampled recoil directions. This leads to identical probability distributions for the energy injection in both simulations. In particular, the simulated isolated halo in \textsc{SphericalDM} is in excellent agreement with that of \textsc{Arepo-2} as detailed in section~\ref{sec:NumericalResults}.
While this implementation differs from previous N-body spherical codes such as \textsc{NSphere}~\cite{Kamionkowski:2025uae}, we nevertheless observe a significant speed up compared to conventional non-spherical N-body simulations while maintaining sufficient numerical stability over evolution times on the order of $t_0$. 

\subsection{Matching simulation and physics}
\label{sec:NumericalMatching}

In the simulations we consider in this paper, we keep the total number of simulated DM particles fixed. This is in contrast to the physical model where the dark matter particles increase with time from the cascading effect. Hence, we represent the DM with a single mass state in the simulation and so the relevant quantity captured is the mass averaged lifetime.  To compute this, we need to take into account the decay rate to different elements in the tower as in~\cite{Gonzalo:2022jac}.  Doing this, we instead have \footnote{The prefactor can be computed using the distribution and decay rate $\Gamma_{l'\to l}$ given in~\cite{Gonzalo:2022jac}. For the scenario of a parent DM mass $m$ decaying into two daughter particles of masses $xm$ and $(1-x)m$ with $x\in[0,1]$, the average decrease in $\sum_im_i\ln(m_i)/m$ per decay is
\begin{equation}
    h=-\int_0^1\dd x\, p(x)[x\ln x+(1-x)\ln(1-x)]\,,
\end{equation}
where $p(x)=\frac{1024}{85\pi}\sqrt{x(1-x)}(1-x+x^2)^2$~\cite{Gonzalo:2022jac} is the probability density of the fraction $x$ of $m$ carried by a daughter particle. The normalization is chosen such that $\int p(x)\dd x=1$, and leads to $
h = 2\ln 2 - \frac{10201}{11900} \approx 0.53$.  The value of $h$ being close to $0.5$ expresses the fact that decay of the tower to allowed daughters is approximately uniform.}
\begin{equation}
   \frac{\dd\, \overline{\ln m}}{\dd t}\approx  -\, 0.53\bar{\Gamma}\approx -\,\Gamma\,,
\end{equation}
where $\overline{\ln m}=\frac{\sum_n m_nN_n\ln m_n}{\sum_n m_nN_n}$, $\bar{\Gamma}=\frac{\sum_n m_nN_n\Gamma_n}{\sum_n m_nN_n}$ denotes the mass-average decay rate and the present-day number-average lifetime is $\tau_0 =1/\Gamma_0 \approx 48\,\mathrm{Gyr}$. The first approximation arises again due to approximately conserving the total DM mass during cascading decays, while the second approximation follows from the approximately self-similar evolution of the mass distribution~\cite{Obied:2023clp}.
Hence, the present-day mass-average lifetime is $\overline{\tau}_0\approx 0.53 \tau_0 \approx 25\;{\rm Gyr}$.

Now, with the above mass-average lifetime of the physical model, we can establish its relation to the simulated lifetime by matching their energy injection rates.
The energy injection rate of the physical cascading process is 
\begin{equation}
    \frac{1}{m_{\rm DM}}\frac{\dd E}{\dd t}\sim \frac12 \overline{\Gamma}\overline{v_{\rm kick}^2}\,,
\end{equation}
where $\overline{v_{\rm kick}^2}$ denotes the decay-weighted mean squared kick velocity.\footnote{Here, the decay-weighted mean squared kick velocity is 
\begin{equation}
    \overline{v_{\rm kick}^2}=2\delta m_{\rm KK}\frac{\sum_n N_n\Gamma_n}{\sum_n n m_{\rm KK} N_n \Gamma_n}=2\delta\frac{\sum_n n^{7/2} N_n}{\sum_n n^{9/2}N_n}\,.
\end{equation}} 
The implemented model simulation mimics the cascading dark matter tower via a nearest-neighbor pair-wise recoil with velocity $v_{\rm kick}$. Furthermore, in the present simulations, the dark matter mass resolution is uniform across all simulated particles, such that all particles have equal mass, $m_{\rm DM}^{\rm sim}$. Then, for every cascading event, the injected energy is $\langle E^{\rm sim}\rangle=m_{\rm DM}^{\rm sim}\big(v_{\rm kick}^2\big)^{\rm sim}$. Then, the energy injection rate for the simulation is
\begin{equation}
    \frac{1}{N^{\rm sim}m_{\rm DM}^{\rm sim}}\frac{\dd E^{\rm sim}}{\dd t}=\Gamma^{\rm sim}\big(v_{\rm kick}^2\big)^{\rm sim}\,.
\end{equation}
Therefore, to match with the physical model, we can identify $v_{\rm kick}^{\rm sim}=\sqrt{\overline{v_{\rm kick}^2}}$ and $\tau^{\rm sim}=2\overline{\tau}$.
In the remainder of this work, (unless otherwise specified) we only report the physical number-average decay lifetime, $\tau$, which is related to the simulated lifetime as
\begin{equation}
    \tau^{\rm sim}\approx 1.06 \tau\,.
\end{equation}

\subsection{Simulation Results}
\label{sec:NumericalResults}

In this section, we explore the effects of CasDM exhibited on an isolated halo.
As CasDM behaves like CDM at early times with $v_{\rm kick}\to 0$, we expect early halo formation to be similar to that of CDM. (This was similarly discussed in section~\ref{sec:AnalyticSetup}.) For this reason, we initialize each simulation at $z=5$ with an NFW halo profile. Following~\cite{Tran:2024vxy,Tran:2025ycf}, the density for $r < r_{200}$ is given by the standard NFW profile in~\eqref{eq:NFW profile}, where $r_{200}$ denotes the virial radius. For $r>r_{200}$, we use an exponential fall-off of the density profile which becomes~\cite{Springel:1998dk}
\begin{equation}
    \rho(r)=\frac{\rho_s}{c(1+c)^2}\left(\frac{r}{r_{200}}\right)^{\epsilon_d}\exp\left(-\frac{r-r_{200}}{r_d}\right)\,,
\end{equation}
where $r_d=r_{200}$ is the decay scale, $c=r_{200}/r_s$ is the concentration, and $\epsilon_d$ is 
\begin{equation}
    \epsilon_d=1-\frac{1+3c}{1+c}\,,
\end{equation}
such that the logarithmic slope of the fall off remains continuous. In particular, the NFW profile can be entirely determined by $(M_{200},c)$ where $M_{200}$ is the total mass enclosed within $r_{200}$. To derive the velocity dispersion, we use the spherically symmetric Jeans equation 
\begin{equation}
    \frac{\partial}{\partial r}\big[\rho(r)\sigma^2(r)\big]=-\rho(r)\frac{\partial \Phi(r)}{\partial r}\,,
\end{equation}
where $\Phi(r)$ denotes the gravitational potential obtained by solving the Poisson equation~\eqref{eq:PhiPoissonEquation}. The positions and velocities of the particles are then drawn from these two distributions. We focus on a halo with $M_{200}=10^{10} M_\odot$, which is relevant to the dwarf galaxies studied later in section~\ref{sec:Data}, and a concentration $c$ that is expected for a typical cold dark matter simulation for the given $M_{200}$ at $z=0$, which is $c\approx 13.08$. With this choice, the NFW parameters specified in \eqref{eq:NFW profile} are 
\begin{equation}
\label{eq:test NFW parameters}
    (\rho_s,r_s,r_{200})\approx (10^{7.0}\,M_\odot/\mathrm{kpc}^3,3.48\,\mathrm{kpc}\,,45.5\,\mathrm{kpc})\,.
\end{equation}
The resolution is set to $N_{200}=10^7$ and the softening length scale is set to $41\,\rm{pc}$.

\begin{figure*}
    \centering
    \begin{subfigure}{.99\textwidth}
        \hspace*{-1.cm}
        \includegraphics[width=\linewidth]{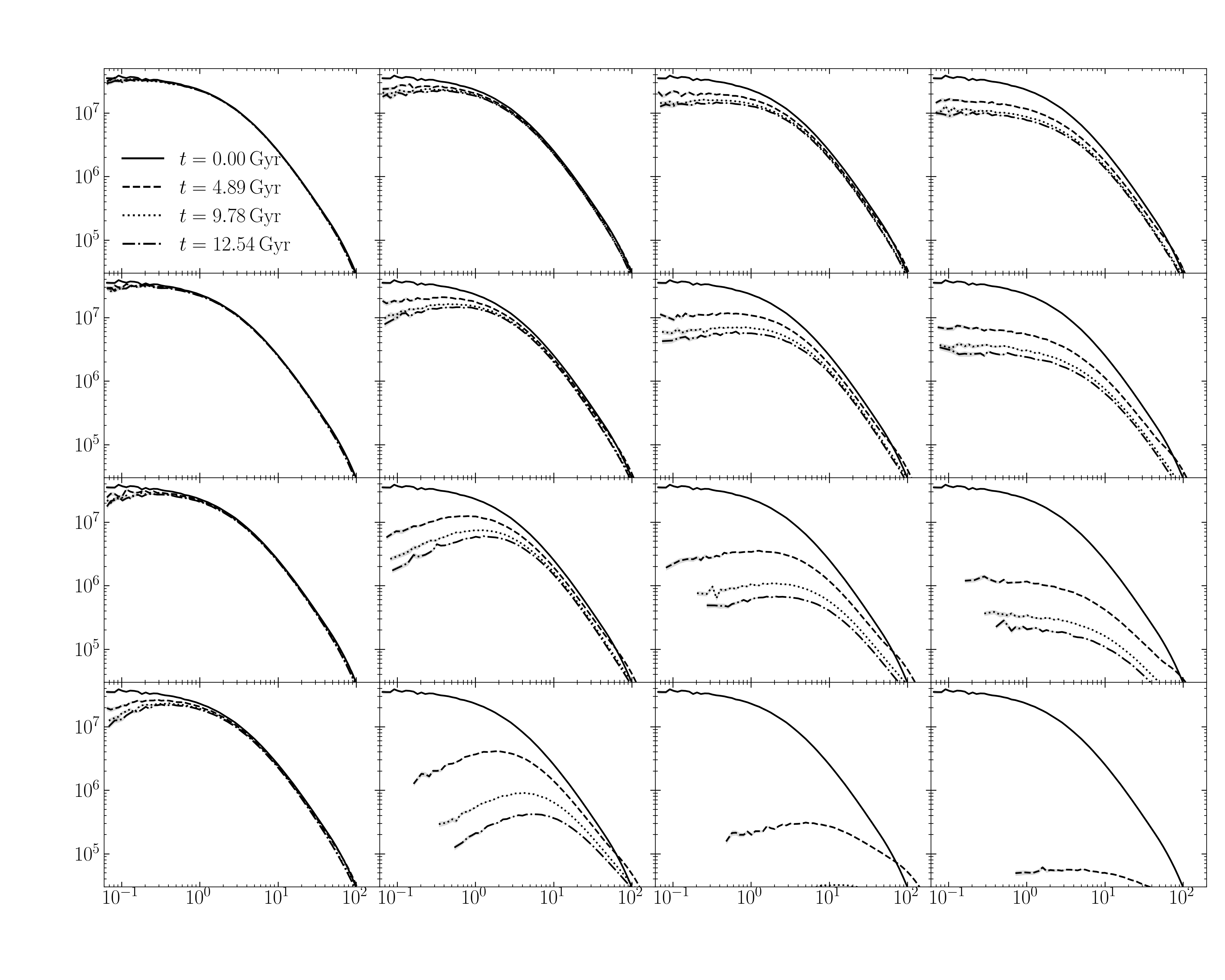}
        \begin{picture}(0,0)
            \put(-240,10){$r\,[\mathrm{kpc}]$}
            \put(-490, 170){\rotatebox{90}{$r\rho\,[M_\odot/\mathrm{kpc}^2]$}}
            \put(-485,370){$v_{\rm kick,0}$}
            \put(-445,370){$=$}
            \put(-410,370){$10\,\mathrm{km/s}$}
            \put(-300,370){$30\,\mathrm{km/s}$}
            \put(-190,370){$50\,\mathrm{km/s}$}
            \put(-85,370){$100\,\mathrm{km/s}$}
            \put(3,370){$\bar{\tau}_0/t_0$}
            \put(10,355){\rotatebox{270}{$=$}}
            \put(10,310){{$2^{5/2}$}}
            \put(10,230){{$2^{3/2}$}}
            \put(10,150){{$2^{1/2}$}}
            \put(10,70){{$2^{-1/2}$}}
    \end{picture}
    \vspace*{-0.5cm}
    \end{subfigure}
    \caption{The density profiles of the isolated halo simulations initialized using an NFW profile with parameters specified in \eqref{eq:test NFW parameters}. The simulation begins at $z=5$ and is evolved to $z=0$. Here, we vary the present day kick velocity and the mass-averaged lifetime $(v_{\rm kick,0},\bar{\tau}_0)$. The solid lines indicate the initial NFW profile while the other line styles indicate the profile at various times in the evolution as specified by the legend.}
    \label{fig:iso halo scan}
\end{figure*}

The density profiles of this isolated halo simulation are shown in figure~\ref{fig:iso halo scan} for various choices of $v_{\rm kick}$ and $\tau$. We observe strong evidence for core formation at $v_{\rm kick,0}\lesssim 30\,\mathrm{km/s}$ and $\bar{\tau}_{0}<2^{1/2}t_0$. In the remainder of this work, we will use $t_0=13.7\,\mathrm{Gyr}$ where this is the age of the universe inferred from the fading dark sector model when fitted to CMB+BAO+SN~\cite{Bedroya:2025fwh}. For this particular galaxy, when $v_{\rm kick,0}\gtrsim 30\,\mathrm{km/s}$, instead of core formation, decay injects too much kinetic energy, which strips the dark matter profile instead.

\begin{figure*}[!tp]
    \centering
    \begin{subfigure}{.49\textwidth}
    \includegraphics[width=\linewidth]{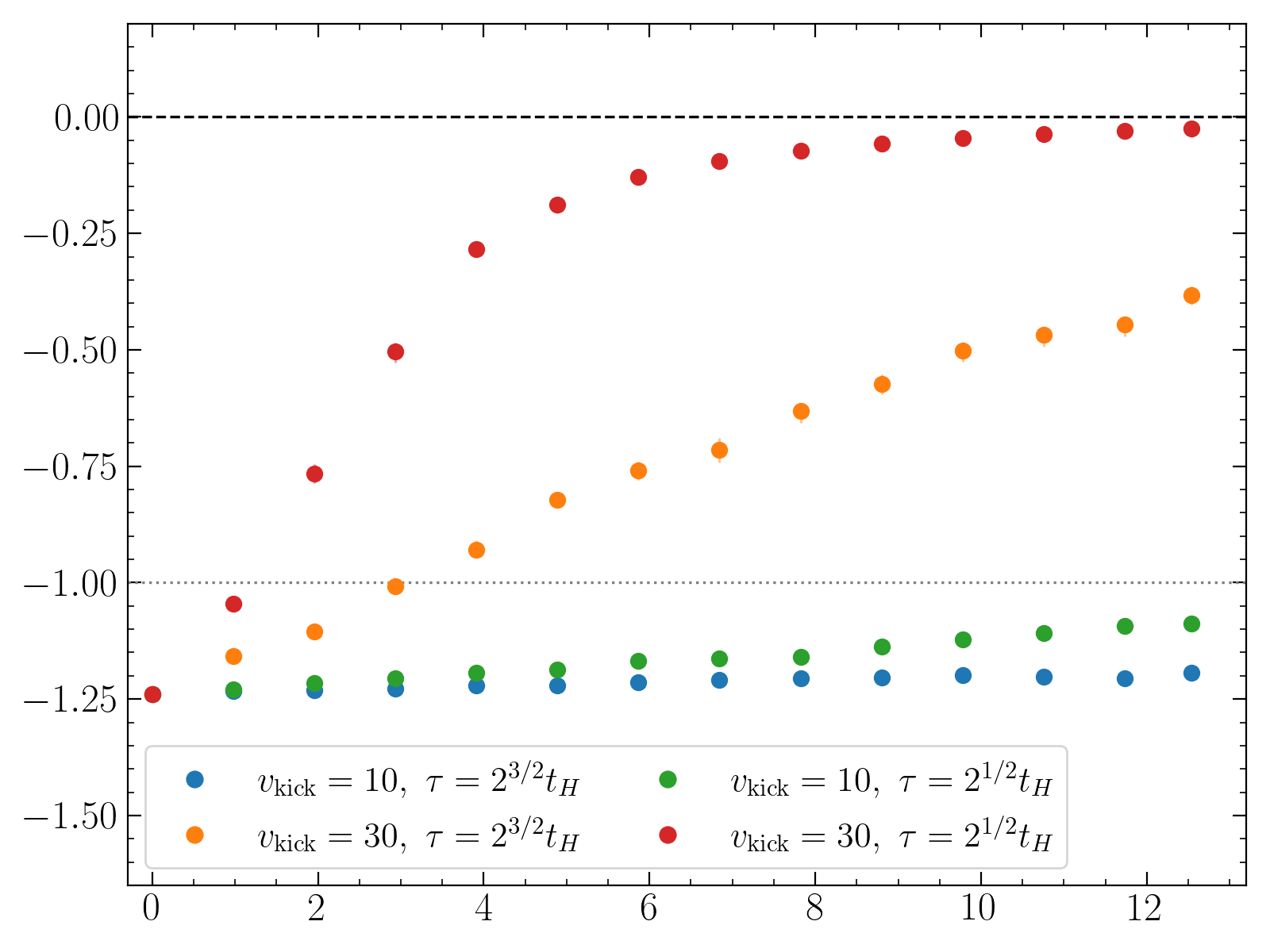}
    \begin{picture}(0,0)
        \put(0,5){$t\,[\mathrm{Gyr}]$}
        \put(-130,75){\rotatebox{90}{$\dd \ln\rho/\dd \ln r$}}
    \end{picture}\vspace*{-0.5cm}
    \caption{Local slope.}
    \end{subfigure}
    \hfill
    \begin{subfigure}{.49\textwidth}
        \includegraphics[width=\linewidth]{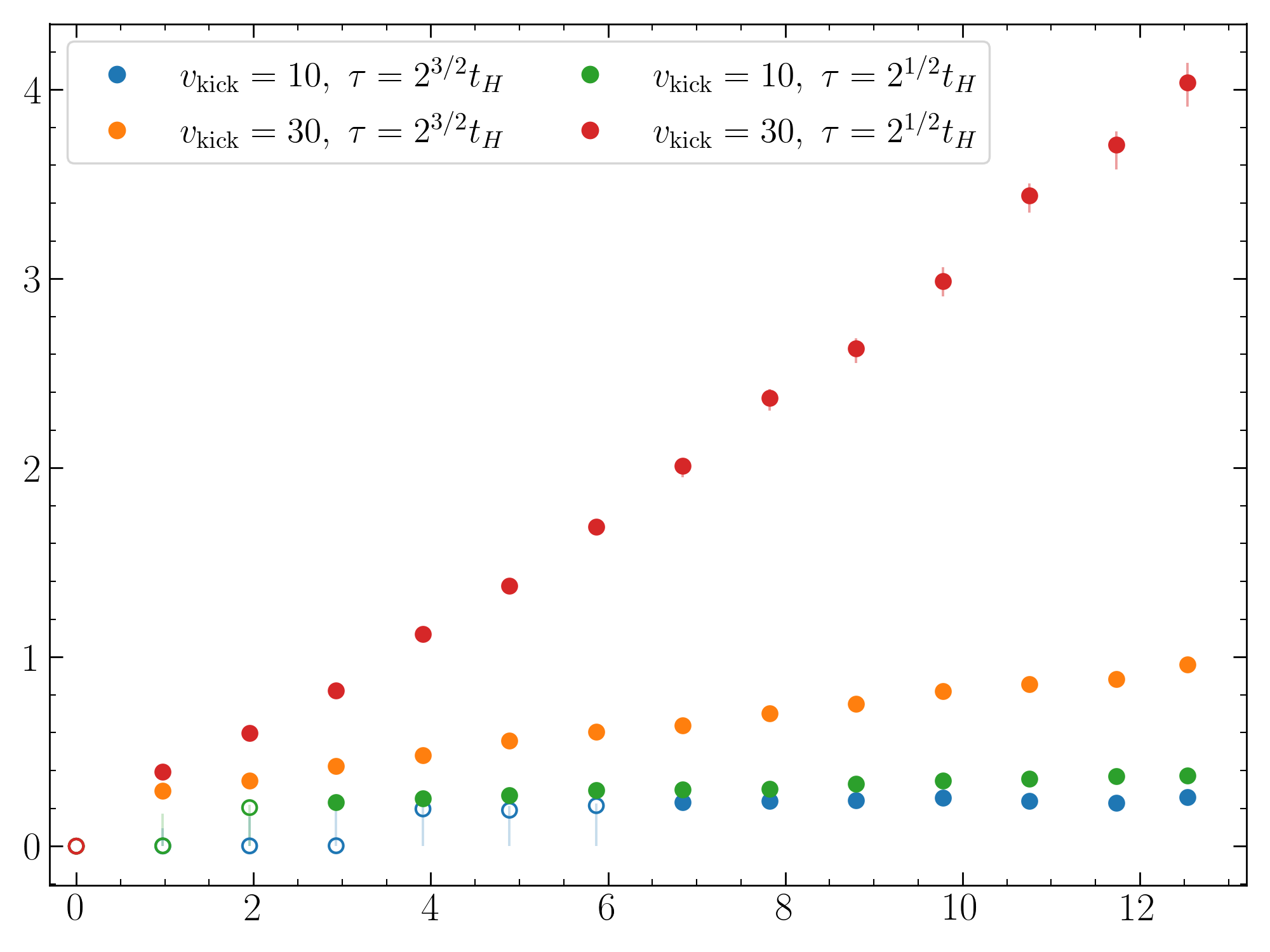}
        \begin{picture}(0,0)
            \put(0,5){$t\,[\mathrm{Gyr}]$}
            \put(-125,90){\rotatebox{90}{$r_{\rho/2}\,[\mathrm{kpc}]$}}
        \end{picture}\vspace*{-0.5cm}
        \caption{Radius}
    \end{subfigure}
    \caption{The evolution of density profiles extracted from the best-fit $\rho_{\mathrm{R17-F24}}$ \eqref{eq:R17-F24} to our simulation results. In (b), the open circles indicate unresolved core radii with the vertical lines indicating the error bars on their values, while the filled circles indicate resolved core radii from the empirical fit.}
    \label{fig:slope}
\end{figure*}

We fit the density profiles with the Robertson--Fischer profile~\cite{Robertson:2016xjh,Fischer:2023lvl,Tran:2024hry}
\begin{equation}
\label{eq:R17-F24}
    \rho_{\text{R17--F24}}(r)=\frac{\rho_c}{\big(1+(r/r_c)^\beta\big)^{n/\beta}\big(1+r/r_s\big)^{3-n}}\,,
\end{equation}
where we fix $n=1,\beta=4$ and fit the parameters $\rho_c,r_c,r_s$.
Fitting the above $\rho_{\text{R17--F24}}$ to the range $(3\epsilon,20)\, {\rm kpc}$, we then extract the local slope of the inner profile density from computing numerically $\dd \ln \rho/\dd \ln r$ within the range of radius $(0.2\,{\rm kpc}\,,1.0\,{\rm kpc})$. In particular, the logarithmic slope of the Robertson--Fischer profile is
\begin{equation}
    \alpha_{\text{R17--F24}}=-\frac{r^4}{r^4+r_c^4}-\frac{2r}{r+r_s}\,,
\end{equation}
controlled by fitted values of $r_c,r_s$.
When $r\ll r_c,r_s$, the profile exhibits a constant-density core. In the intermediate regime $r_c\ll r \ll r_s$, the profile exhibits an NFW cusp with $\alpha\approx -1$. In the outer halo, $r\gg r_c,r_s$, the slope asymptotes to $\alpha\to -3$.
The results are shown in figure~\ref{fig:slope} where we have chosen the four pairs of $(v_{k,0},\tau_0)$ where the profiles show the most amount of coring as indicated in figure~\ref{fig:iso halo scan}.

The isolated halo results above were obtained with \textsc{Arepo-2}, while the fits to data in section~5 use \textsc{SphericalDM}. Before turning to the data, we check that the two codes agree by evolving identical initial conditions for NGC~2366, one of the galaxies we fit in section~\ref{sec:Data}, with $1.4\times10^7$ particles, both for $(v_{\rm kick,0},\tau_0/t_0)=(50\;{\rm km/s},7/2)$ and for a CDM run with no decays. In both tests, the resulting rotation curves agree to within about $1\%$ for $r>1\;{\rm kpc}$ at all times, roughly an order of magnitude smaller than the change caused by decays. Inside $1\;{\rm kpc}$, the differences are at most about $0.6\sigma$ of the NGC~2366 measurement uncertainties and are slightly larger in the decaying run. We attribute these larger differences to the decays removing particles from the center of the halo, where the softened force \eqref{eq:ArepoForce} of \textsc{Arepo-2} and the radial binning \eqref{eq:SphericalDMMass} of \textsc{SphericalDM} are expected to differ most.

\section{Comparison with Data}
\label{sec:Data}

\subsection{Data and Fitting Procedure}
\label{sec:DataFitting}

\begin{figure}[!tp]
    \centering
    \includegraphics[width=\linewidth]{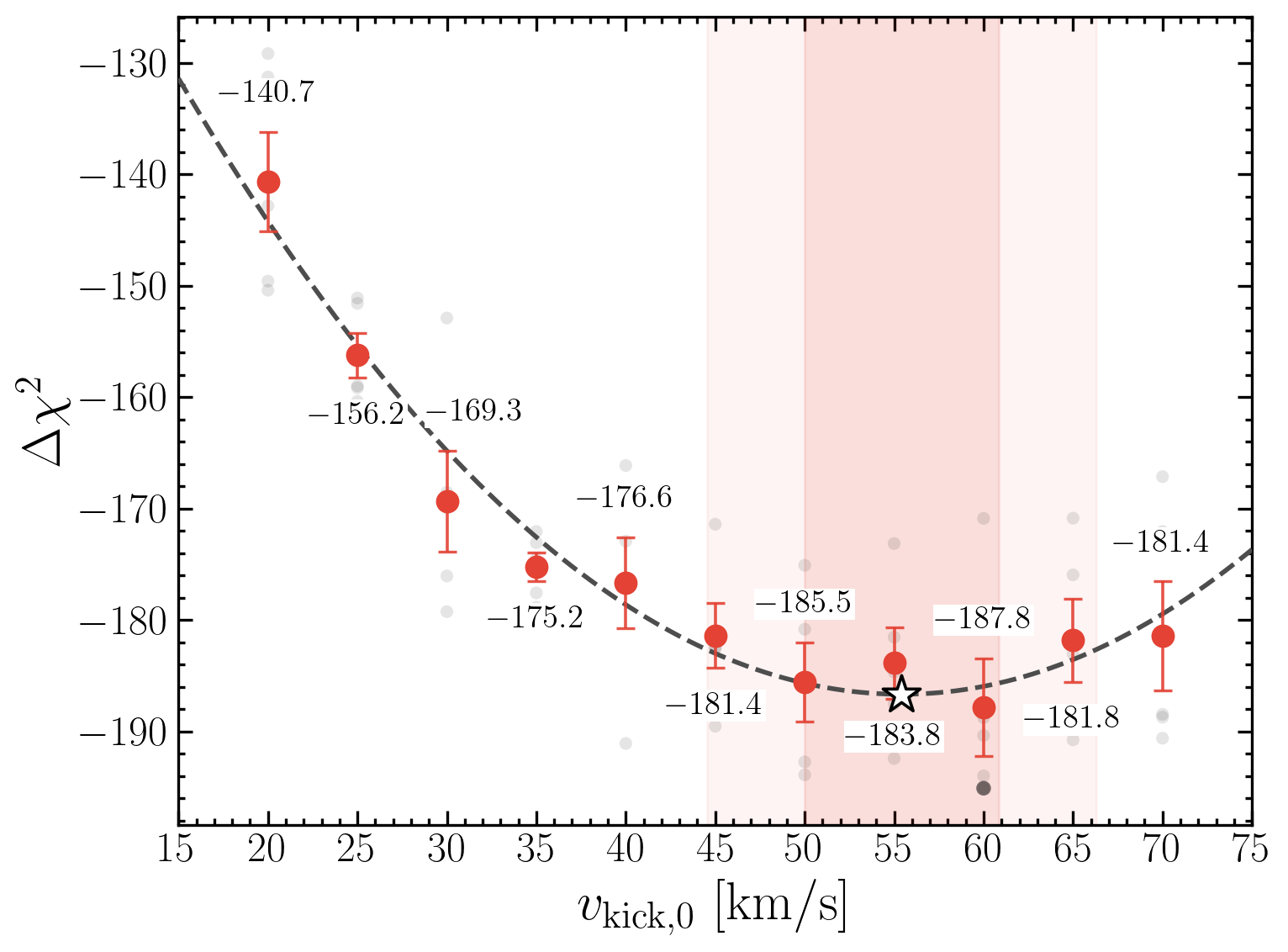}
    \caption{
    The $\Delta\chi^2$ of CasDM at $\tau_0/t_0=7/2$ compared against the best-fit NFW profiles at various $v_{\rm kick,0}$, using the DM-only rotation curves of 7 dwarf galaxies in the LITTLE THINGS catalog. The faint gray points indicate the simulated total $\chi^2$ from the five runs at each $v_{\rm kick,0}$, with the solid black point at $v_{\rm kick,0}=60\,\mathrm{km/s}$ indicating the overall simulated best-fit $\Delta\chi^2=-195$. The dark and light red shaded regions indicate the $1\sigma$ and $2\sigma$ ranges for $v_{\rm kick,0}$ while the star indicates the interpolated best-fit $\Delta\chi^2=-187$, which are all inferred from the quadratic fit~\eqref{eq:quadratic}. 
    }
    \label{fig:constraint}
\end{figure}

We test our model against objects from the LITTLE THINGS catalog~\cite{Hunter:2012un} which is an HI survey for irregular dwarf galaxies within 11$\;{\rm Mpc}$. Of the 37 irregulars and 4 blue compact dwarfs surveyed by LITTLE THINGS, 26 dwarf galaxies have high-resolution rotation curves and mass models derived by~\cite{Oh:2015xoa} using additional data from Spitzer~\cite{2006ApJS..162...49H}. This database of 26 objects contains mass models that split the rotation curves into contributions from the gas, stars and DM-only. These dwarf galaxies provide an ideal testing ground for our model.

Dwarf galaxies are expected to harbor the clearest signals of decaying dark matter because they are dark matter dominated and have small rotational velocities so the coring effects of DM decay are more pronounced. In particular, the size of the core $\Delta r$ is proportional to $(v_{\rm kick}/v_{\rm max})^2$ and most of these galaxies have maximum measured rotation velocities in the range of 20-70$\;{\rm km/s}$. As such, for our preferred range of kick velocities $v_{\rm kick} \sim 50\;{\rm km/s}$, we expect to find a core of size a few hundred pc to $\sim 1\;{\rm kpc}$. This is to be contrasted with heavier galaxies, say at $10^{12} M_\odot$, which would have a core of size $\mathcal{O}(100)\;{\rm pc}$ which is negligible compared to their scale radius $r_s$. In addition, the fact that dwarf galaxies are dark matter dominated gives us some confidence that DM physics is the cause of core formation although baryonic feedback effects cannot be ruled out at present~\cite{Bullock:2017xww,sales2022baryonic,governato2012cuspy,teyssier2013cusp,Garrison-Kimmel:2013yys}. 

Despite their general suitability for detecting dark matter signals, not all 26 dwarf galaxies with rotation curves~\cite{Oh:2015xoa} can be used for our purposes and we perform our analysis on 7 objects. The remaining 19 objects either do not have DM-only rotation curves (4 objects), have data that is too noisy to be consistent with an NFW profile or any small deviation from it (7 objects), too sparse (4 objects) or the data is not of a sufficiently high quality to distinguish decaying DM from CDM (4 objects). The 18 objects we do not analyze are shown in figure~\ref{fig:exclude}.\footnote{We do not present the rotation curve of DDO 70 as the reported observed rotation curves coincides with the model predicted values (within numerical precision) in the data publicly available on \href{https://vizier.cfa.harvard.edu/viz-bin/VizieR-3?-source=J/AJ/149/180/rotdm}{VizieR}.} The reasons for the latter expectation are as follows:
\begin{itemize}
    \item for three objects (DDO 43, DDO 52 and Haro 36) the core is resolved, as can be seen in DDO 52 for example, but the errors in the data are too large to give any statistical significance.
    \item for one object (DDO 216), the data range is small relative to the errors making the effects of DM decays degenerate with the normalization of the profile and it is not possible to disentangle the two.
\end{itemize}
The remaining 7 objects where data can be used to study decaying dark matter are the focus of this work.

To study the effects of decaying DM, we fit the DM-only rotation curves of these objects to two kinds of profiles. The first is the NFW rotational velocity:
\begin{equation}
    V_{\rm NFW}(r,V_{200},c)=V_{200}\sqrt{\frac{\ln(1+cx)-\frac{cx}{1+cx}}{x\bigg[\ln(1+c)-\frac{c}{1+c}\bigg]}}\,,
\end{equation}
where $x:=r/r_{200}=10H_0r/V_{200}$ and we fit $c,V_{200}$ to data using $H_0=70\,\mathrm{km/s/Mpc}$. We impose a non-negative prior $[0,100]$ on $c$ to ensure the profile is physical. We report the best-fit values of the NFW profile fits in table~\ref{tab:dwarf} and comment on these results in section~\ref{sec:DataResults}. 

The second fitting is done by evolving NFW profiles with CasDM dynamics to present day and comparing the simulated results with observed data. Motivated by the theoretical predicted lifetime derived in~\eqref{eq:number average}, we fix $\tau_0/t_0=7/2$ for our CasDM simulations and vary $v_{\rm kick,0}\in[20,70]\,{\rm km/s}$ to investigate how CasDM can lead to a better fit to the rotation curves among the aforementioned 7 objects within the LITTLE THINGS catalog. Therefore, relative to CDM, CasDM only has one additional parameter $v_{\rm kick,0}$. The upper bound on $v_{\rm kick,0}$ is motivated by cosmological constraints found in~\cite{Obied:2023clp}. 
Using \textsc{SphericalDM} to evolve these objects, we additionally optimize over the initial NFW profile of the dwarf galaxies. In particular, with smaller kick velocities at early times we expect halo formation to proceed approximately as in CDM (see section~\ref{sec:AnalyticSetup}), so we initialize each simulation at $z = 5$ with an NFW profile of the same form as~\eqref{eq:NFW profile} and let the decays reshape it by evolving it with the CasDM dynamics to $z=0$. Then, for a fixed choice of $(v_{\rm kick,0},\tau_0)$ of CasDM, we minimize $\chi^2_{\rm CasDM}$ by varying $(\log M_{200}/M_\odot, \log c)$ within the ranges $[8,12]\times [0,2]$.\footnote{This is a conservative range as can be seen by the best-fit initial NFW parameters in table~\ref{tab:dwarf}. However, as a validation to reproduce the NFW best-fit profiles when $v_{\rm kick,0}=0\,\mathrm{km/s}$ with our minimization algorithm in $\chi^2$, we instead vary $(\log M_{200}/M_{\odot}\,,c)$ within the range $[5,15]\times [0,100]$.} With the best-fit initial conditions for CasDM, we compute the $\Delta\chi^2$ relative to the best-fit NFW profile across the 7 dwarf galaxies.

\subsection{Results}
\label{sec:DataResults}
The rotation curves we study constrain the rate of heat injection $v_{\rm kick,0}^2/\tau_0$. The analytic estimate in~\eqref{eq:rhofixedPhi} already contains hints of this degeneracy which is most visible when $\Gamma t \ll 1$ so that $x \approx \Gamma t$. This is a reasonable approximation given the decay rate $\Gamma = 2/(7t_0)$ we calculated in section~\ref{sec:DDTower}. With this approximation, we see that for $r > \Delta r$, the profile depends only on the combination $x\Delta r$ which is proportional to $v_{\rm kick,0}^2/\tau_0$, the heat injection rate. Therefore, as long as most data points lie at $r \gtrsim \Delta r$, we expect a degeneracy along constant heat injection rates. This is indeed what we see in our fits to the LITTLE THINGS data. In particular, our simulations are consistent with a degeneracy along constant $v_{\rm kick,0}^2/\tau_0$ for $\tau_0/t_0 \in [0.5,4.5]$ and $v_{\rm kick,0} \in [0,60]\;{\rm km/s}$. As such, to obtain meaningful bounds on the model parameters we use the theoretical value $\tau_0 = 7t_0/2$ for the lifetime to break this degeneracy. For this fixed lifetime, the CasDM model depends on only one additional parameter, namely the kick velocity.

For each value of the kick velocity, we fit the initial conditions for each of the 7 galaxies in table~\ref{tab:dwarf} with an NFW profile in such a way that the evolution from this initial profile reproduces the observed data. This procedure is described in more detail in section~\ref{sec:DataFitting}. We repeat this fitting procedure for five times and extract the mean and standard deviation of $\chi^2$ for a given kick velocity. The statistical noise arises due to relatively low resolution in particle numbers and the minimization procedure in the parameter space $(M_{200},c)$ for their initial conditions.\footnote{The final profile compared with data is simulated with $\sim 10^6$ DM particles and numerically convergent with higher-resolution simulations.}
Then, comparing the $\chi^2$ from this fitting procedure against the $\chi^2$ from a non-decaying NFW profile, we obtain figure~\ref{fig:constraint} where we show the statistical distribution of the total $\Delta \chi^2$ from the 7 galaxies we study. The $\Delta \chi^2$ values we find have a rough plateau for $v_{\rm kick,0}$ between $35$-$65\;{\rm km/s}$ with the lowest sampled point at $v_{\rm kick,0} = 60\;\rm {km/s}$ where the simulated best-fit $\Delta\chi^2$ is $-195$. The rotation curves corresponding to this sampled best-fit point are displayed in figure~\ref{fig:LITTLE THINGS}. In order to extract a best-fit value for $v_{\rm kick,0}$, we fit the $\Delta\chi^2$ to a quadratic profile:
\begin{equation}
\label{eq:quadratic}
    \Delta\chi^2(v_{\rm kick,0})=\Delta\chi_{\rm min}^2+a(v_{\rm kick,0}-v_{\text{best-fit}})^2\,.
\end{equation}
This gives an estimated $1\sigma$ confidence interval for $v_{\rm kick,0}$: 
\begin{align}
\label{eq:yay}
    v_{{\rm kick},0}=55\pm 5\,\mathrm{km/s}\,.
\end{align}
In particular, the interpolated best-fit at $v_{\rm kick,0}\approx 55\,\mathrm{km/s}$ has $\Delta\chi^2=-187$ when compared to the best-fit NFW profiles. 

This large improvement in the goodness-of-fit is driven mainly by inner regions of the halo profile as can be seen from the cumulative $\chi^2$ in figure~\ref{fig:LITTLE THINGS}. This inner halo is precisely where the NFW profile fails to provide a good fit to observations. That NFW fails to fit the observed rotation curves can be seen from table~\ref{tab:dwarf} where, for 3 of the 7 galaxies, the fit prefers $c\rightarrow 0$ (the prior boundary) with $M_{200} \gtrsim 10^{13} M_\odot$. It is easy to understand this trend by considering the example of UGC 8508 where the data range is within the inner halo core. We see that the NFW circular velocity profile is proportional to $r^{1/2}$ for small radii and flattens out further for radii larger than $r_s$. This is to be contrasted with a cored halo which has $v \propto r$ for the core before flattening out. Because of this radial dependence, the NFW profile is steepest near the inner region and flattens out at larger radii. The observed rotation curve does not flatten out like $r^{1/2}$ and is on average steeper. The only way for an NFW profile to fit this data is by pushing $r_s \rightarrow \infty$ (i.e., $c\rightarrow 0$) to ensure that the curve is as steep as possible and making $M_{200}$ large enough to match the normalization. This leads to a compromise where the theoretical NFW fit overshoots the data at small radii and undershoots at large radii as seen in UGC 8508. A similar effect is at play in the remaining galaxies that have $c\rightarrow 0$. This failure of the NFW profile to fit these rotation curves is a manifestation of the core-cusp problem~\cite{de2010core} in the galaxy sample we are studying. The cascading DM fits do not need this limit of large $r_s$ and large mass as can be seen by the best-fit initial parameters in table~\ref{tab:dwarf}.

From the inferred value of the kick velocity~\eqref{eq:yay}, for $\tau_0 = 7t_0/2$ fixed by the argument of section~\ref{sec:DDTower}, we can deduce the size of the extra dimension. This can be done by substituting the expression for the DM mass~\eqref{eq:mDM} into the kick velocity of equation~\eqref{eq:v time}\footnote{The cascade averaging reduces \(v^2\) by \(h\simeq0.53\simeq1/2\) explaining the $\sqrt 2$ in this equation.} which gives:
\begin{align}
    \label{eq:radius-from-kick}
    R = \left(\frac{\sqrt 2}{v_{\rm kick,0}}\right)^{7/3}\left(\frac{\delta^5 \beta^2 t_0}{\MPl^2}\right)^{1/3} \approx (11 \pm 3\,\mu{\rm m})\,\beta^{2/3}\delta^{5/3}
\end{align}
This is within the range anticipated in~\cite{Montero:2022prj} and could be probed by current experiments.

\section{Discussion and Conclusions}
\label{sec:Discussion}
In this paper, we have studied how near-threshold decays in a cascading dark matter tower reshape cuspy halos. In our model, the two massive daughters receive kicks, and the daughter particles can themselves decay again. Both the analytic estimates and the isolated halo simulations show how this process can lower the central density. The effect depends on the kick velocity relative to the orbital velocity. For a sufficiently weakly bound halo, a daughter can escape and the loss of dark matter can extend well beyond the core.

For the 7 LITTLE THINGS galaxies in table~\ref{tab:dwarf}, the cascading DM profiles give a better fit than NFW at a common present kick velocity of about $55\pm 5\,\mathrm{km/s}$ and a lifetime at the theoretically-derived value $\tau_0=\tfrac72t_0$. We obtain this result by fitting the initial halo parameters of each galaxy. When the lifetime is varied, we find an approximate degeneracy for constant values of the heat injection rate, $v_{\rm kick,0}^2/\tau_0$. This is also apparent in the analytical estimates that we have in section~\ref{sec:AnalyticEstimates}. The rotation curves therefore do not give an independent determination of $\tau_0$. Fixing it to the theoretical value suggested by the tower breaks this degeneracy and allows a direct determination of the kick velocity. The measured $v_{\rm kick,0}$ then implies the size of the extra dimension~\eqref{eq:radius-from-kick}:
\begin{align}
    R = (11 \pm 3\,\mu{\rm m})\,\beta^{2/3}\delta^{5/3}.
\end{align}
An extra dimension of this size is within the reach of current table-top gravitational experiments.

Baryonic feedback could provide an alternative explanation to the observed cored profiles since it can lower the central dark matter density through repeated outflows~\cite{governato2012cuspy,chan2015impact}. Indeed, the LITTLE THINGS galaxy sample was found to be consistent with particle hydrodynamic simulations which include effects of baryonic feedback~\cite{Oh:2015xoa}. Feedback-calibrated profiles, such as coreNFW, have also been used to fit most galaxies in our sample~\cite{read2016understanding,read2017stellar}. That said, the community has not reached consensus on the role baryonic feedback plays with some simulations showing no core formation~\cite{Bose:2018oaj} and failure to reproduce the diversity of observed rotation curves~\cite{Oman:2015xda,santos2020baryonic}. The status of baryonic solutions is reviewed in~\cite{sales2022baryonic}.

Other modifications to dark matter physics could produce similar phenomenology and allow for the formation of halo cores. As an example, we comment on models with self-interacting dark matter (SIDM) which also have important differences when compared to our cascading DM. In models of SIDM, scattering can redistribute the injected energy and lead to core collapse producing a cuspier halo than NFW. This cannot happen in models of decaying DM such as ours and provides a handle to distinguish our model.

The decays we study also affect halos smaller than those in our sample. In these halos, kick velocities near 50 km/s can exceed the halo escape velocity and can destroy the halo. This effect means that satellite counts provide a constraint to our model. For example,~\cite{DES:2022doi} set lower limits on dark matter decays of the form $\chi \rightarrow \chi'\gamma_D$ so that the lifetime $\tau \geq 29\;{\rm Gyr}$ for 40 km/s kicks. The values we find are consistent with these limits. 

In addition to decays, our model has a fifth force mediated by the light scalar field as discussed in section~\ref{sec:DDTower}. Cosmological simulations give a preference for a fifth force whose strength is about 0.5\% the strength of gravity corresponding to a value of $c'\approx 0.05$. Such a force can displace a galaxy's halo relative to its stellar disk and cause the disk to warp as discussed in~\cite{Desmond:2018kdn,Desmond:2020gzn}. Recently, this effect has been studied in the context of 3968 edge-on disks and used to bound $c' < 0.029$ in mild tension with the cosmologically preferred value~\cite{Desmond:2026lds}. This conclusion could be sensitive to details of modeling the halo mass and its concentration, its cored vs. cuspy profile and how much of the bend survives in images. In a preliminary analysis, we found that these effects could relax the bound from galaxy warps rendering the cosmologically preferred value of $c'$ consistent at 1$\sigma$. We leave a more detailed study of these effects for the future.

\section*{Acknowledgements}
We would like to thank Marc Kamionkowski, Xuejian Shen, Tracy Slatyer, and Vinh Tran for helpful conversations. We would also like to thank the SCGP for the 2024 summer workshop in physics where this work was initiated. DW thanks UNC Chapel Hill for the kind hospitality during the final stage of this work. 

The simulations in this paper were performed on the FASRC Cannon cluster supported by the FAS Division of Science Research Computing Group at Harvard University and on the Sycamore cluster supported by Research Computing group at the University of North Carolina at Chapel Hill.
The implementation of \textsc{SphericalDM} is available at \href{https://github.com/dhwu14/SphericalDM}{\faGithub\ \texttt{dhwu14/SphericalDM}}.
We used OpenAI ChatGPT-6 to assist with implementation and documentation of CasDM across \textsc{Arepo-2} and \textsc{SphericalDM}. The GitHub repository includes further validations carried out by the authors.

The work of CV and DW is supported in part by a grant from the Simons Foundation (602883, CV) and the DellaPietra Foundation.

\bibliography{apssamp}

\onecolumngrid
\appendix

\section{Core formation from near-threshold decays}
\label{app:coreFormation}
In this appendix we calculate the evolution of the inner profile of an NFW halo starting from the Boltzmann equations and by making some approximations so that the problem is analytically tractable. The discussion in this appendix is as follows. We start by presenting the Boltzmann equations for our system which describe the evolution of the distribution functions relevant for the near-threshold decay $\chi \rightarrow dd$ where $m_\chi \approx 2 m_d$. As usual, these are equations for the distribution functions $f_\chi$ and $f_d$ of the parent and daughter particles. We then rewrite these equations as evolution equations in energy space. This recasting of the equations is exact, however we solve the resulting system by making two main approximations. The first ignores the angular momentum dependence of the daughter particles and the second ignores the time-evolution of the gravitational potential. After presenting this solution, we comment on the error incurred by making these approximations.

The Boltzmann equations governing the evolution of $f_\chi$ and $f_d$ can be derived following standard textbook methods and are given by:
\begin{align}
    \frac{\partial f_\chi}{\partial t} + \mathbf v\cdot\nabla_xf_\chi - \nabla\Phi\cdot\nabla_vf_\chi &= -\Gamma f_\chi \,,\\
    \frac{\partial f_d}{\partial t} + \mathbf v\cdot\nabla_xf_d - \nabla\Phi\cdot\nabla_vf_d &= 2\Gamma\int\frac{d\Omega_n}{4\pi}\,f_\chi(\mathbf x,\mathbf v - v_{\rm kick}\hat n,t)\,,
\end{align}
where $\Phi$ is the gravitational potential in the halo and $n_s$ ($s\in \{\chi, d\}$) is the number density obtained by integrating the respective distribution function over the velocity. In our convention $\Phi<0$ and goes to zero at infinity. We note two simplifications we made in writing the above equations. First, we are assuming that the decay rate $\Gamma$ and the kick velocity $v_{\rm kick}$ are time independent, unlike the case we study in the bulk of this paper. This does not affect the qualitative results which can still be used to gain intuition for the behavior of the system with time-dependent $\Gamma$ and $v_{\rm kick}$. Second, we are studying one-generation decays and assuming that the daughter particles are stable. Again, this is unlike the full model studied in this paper but this assumption does not affect our results.

The above Boltzmann equations are difficult to solve in full generality. However, we may simplify the system by making use of the following fact. For slowly decaying dark matter the dynamics of the halo operate on two different timescales. There is the fast dynamical time of the particle orbits and the slow evolution of the halo profile, including the slow evolution of the gravitational potential $\Phi$. Since we are interested in understanding the evolution of the halo profile we can average over the fast motions. In practice, this can be done by rewriting the system in terms of variables that are conserved along orbits, namely the energy and angular momentum. Doing this will remove the streaming terms in the Boltzmann equations and leave the collision terms whose effect we are trying to understand. This is analogous to using comoving momentum in cosmology to remove terms of the form $H p \partial_p f$. 

In principle, we should define new distribution functions by projecting the old distribution functions onto energy and angular momentum since these are the two quantities conserved in central potentials. However, we can simplify this treatment by assuming that the parent distribution is isotropic, i.e., it depends only on energy. Furthermore, we will assume that the daughter particles produced by decays have a distribution function independent of angular momentum, i.e., they are distributed evenly among all allowed angular momenta. The first statement is an assumption about the parent distribution and these distributions solve the equations exactly so no approximation is involved. The second statement is an approximation we make to simplify the equations and we discuss the errors it introduces later. With this in mind, we define the energy distribution:
\begin{align}
    N_s(E,t) = \int d^6w\;\delta\big(E - E(w,t)\big)\,f_s\,,
\end{align}
where we will use $w = (\mathbf{x}, \mathbf{v})$ as coordinates of phase space and $E = \frac12v^2 +\Phi(r,t)$ is the energy per unit mass where $\Phi<0$ in our convention. $N_s(E,t)$ denotes the number of particles with energy $E$. For an isotropic $f(E)$ (i.e., one that is independent of the angular momentum $L$), we have $N = f g$ where
\begin{align}
    g(E) = 16\pi^2\int_0^{r_{\max}}dr\;r^2\sqrt{2\big(E-\Phi(r)\big)}\,,
\end{align}
is the density of states and $r_{\rm max}$ is defined by $\Phi(r_{\rm max}) = E$. The equation $N=fg$ expresses the number of particles with energy $E$ as the product of the density of particles in phase space $f(E)$, and the volume of phase space $g(E)$ at energy $E$. 

In order to recast the system of Boltzmann equations in terms of the energy distributions, we take a time derivative of $N_s(E,t)$ and substitute for $\pd_t f_s$ using the Boltzmann equation. The differential operator $\mathbf v\cdot\nabla_x - \nabla\Phi\cdot\nabla_v$ can then be moved to act on $\delta(E-E(w,t))$ by integrating by parts which vanishes since this operator annihilates $E$. The remaining equations are then:
\begin{align}
    \frac{\partial N_\chi}{\partial t} + \frac{\partial}{\partial E}\Big[N_\chi\,\langle\partial_t\Phi\rangle_{\chi,E}\Big] &= -\Gamma\,N_\chi(E,t)\,,\\
    \frac{\partial N_d}{\partial t} + \frac{\partial}{\partial E}\Big[N_d\,\langle\partial_t\Phi\rangle_{d,E}\Big] &= 2\Gamma\int d^6w\;\delta\big(E - E(w,t)\big)\,\int\frac{d\Omega_n}{4\pi}\,f_\chi(\mathbf x,\mathbf v - v_{\rm kick}\hat n,t)\,,
\end{align}
where we have defined 
\begin{align}
    \langle\partial_t\Phi\rangle_{s} = \frac{1}{N_s}\int d^6w\;\delta\big(E - E(w,t)\big)\,f_s\,\partial_t\Phi\,,
\end{align}
which gives the rate of change of the gravitational potential averaged over particles with energy $E$. 

The collision term of the daughter equation still depends on $f_\chi$ and we would like to rewrite it in a way that depends on $N_\chi$ instead. This is not possible in general but it can be done for parent distributions $f_\chi$ that depend on the parent energies only. As mentioned above, this is an assumption about the parent distribution, but it involves no approximations. In particular, a parent distribution that depends on $E$ only solves the Boltzmann equations without collision terms, i.e., when ignoring the slow dynamics. In order to proceed, we make the assumption that: 
\begin{align}
    f_\chi(\mathbf x,\mathbf v - v_{\rm kick}\hat n,t) = f_\chi\left(\frac12|\mathbf v - v_{\rm kick}\hat n|^2 + \Phi(r,t), t\right)\,.
\end{align}
In general, time evolution will induce a dependence on the angular momentum. However, as we will see below, this does not happen for the parent distribution if one neglects changes in the gravitational potential. Since one of our approximations will be exactly that, it is enough to consider parent distributions with $E$ dependence only. With this assumption, we can rewrite the collision term of the daughter equation by introducing an additional integral and $\delta$-function:
\begin{align}
    C_d &= 2\Gamma\int d^6w\;\delta\big(E - E(w,t)\big)\,\int\frac{d\Omega_n}{4\pi} \int dE' \delta\left(E' - \frac12|\mathbf v - v_{\rm kick}\hat n|^2 - \Phi(r,t)\right)f_\chi(E', t) \\
    &\equiv 2\Gamma \int dE' K(E',E) N_\chi(E',t)\,,
\end{align}
where we used the fact that $N_\chi = g f_\chi$, since $f_\chi$ only depends on energy, and defined the kernel:
\begin{align}
    K(E',E) = \frac{1}{g(E')}\int d^6w\int\frac{d\Omega_n}{4\pi} \delta\big(E - E(w,t)\big)\delta\left(E' - \frac12|\mathbf v - v_{\rm kick}\hat n|^2 - \Phi(r,t)\right)\,.
\end{align}
This kernel expresses the probability density that a parent with energy $E'$ decays to a daughter particle of energy $E$. It can be simplified by integrating the $\delta$ functions (see appendix~\ref{app:kernel}) which gives:
\begin{align}
    K(E',E) &= \frac{8\pi^2\,r_*^3(E,E')}{3\,v_{\rm kick}\,g(E')}\,,\\
    \Phi(r_*) &= \Phi_* \equiv \frac{E+E'}{2} - \frac{(E-E')^2}{2v_{\rm kick}^2} - \frac{v_{\rm kick}^2}{8}\,.
\end{align}
In summary, the Boltzmann equations now take the form:
\begin{align}
    \frac{\partial N_\chi}{\partial t} + \frac{\partial}{\partial E}\Big[N_\chi\,\langle\partial_t\Phi\rangle_{\chi}\Big] &= -\Gamma\,N_\chi(E,t)\,,\\
    \frac{\partial N_d}{\partial t} + \frac{\partial}{\partial E}\Big[N_d\,\langle\partial_t\Phi\rangle_{d}\Big] &= 2\Gamma\int dE'\;K(E', E)\,N_\chi(E',t)\,.
\end{align}
with the above expression for $K(E',E)$.

The above equations are general and can be applied to any spherically symmetric gravitating system satisfying the assumptions we made. To proceed, we specialize to the interior NFW profile with $\rho(r) = \rho_s r_s /r$. The enclosed mass is $M(<r) = 2\pi \rho_s r_s r^2$ and the potential is:
\begin{align}
    \Phi(r) = \Phi(0) + \kappa r,\quad \kappa = 2\pi G\rho_sr_s,\quad \Phi(0) = -4\pi G\rho_sr_s^2\,.
\end{align}
For convenience let us shift the energies by $\Phi(0)$:
\begin{align}
    \varepsilon\equiv E - \Phi(0) = \kappa r + \tfrac12v^2\;\ge0\,.
\end{align}
For this potential, we get the density of states:
\begin{align}
    g(\varepsilon) = 16\pi^2\int_0^{\varepsilon/\kappa}dr\;r^2\sqrt{2\big(\varepsilon-\kappa r\big)} = \frac{256\sqrt{2}\pi^2}{105}\frac{\varepsilon^{7/2}}{\kappa^3}\,.
\end{align}
Using this density of states, we have an expression for the kernel $K(\varepsilon',\varepsilon)$ for which:
\begin{align}
    \kappa r_* = \frac{\varepsilon+\varepsilon'}{2} - \frac{(\varepsilon-\varepsilon')^2}{2v_{\rm kick}^2} - \frac{v_{\rm kick}^2}{8}\,,
\end{align}

Next, we find a suitable parent distribution function. Using Eddington inversion (see for example~\cite{Kamionkowski:2025uae}), it is easy to see that the (angular-momentum-independent) distribution function that produces an NFW-like $1/r$ cusp is unique and is given by: 
\begin{align}
    f_0(\varepsilon) = A\,\varepsilon^{-5/2},\qquad A = \frac{3\kappa\rho_sr_s}{8\sqrt2\,\pi}\,.
\end{align}

In a fixed potential, one can solve the equations for $N_s$ and then determine $\rho(r)$ by integrating over energies. This gives:
\begin{align}
    \rho^{\text{fixed $\Phi$}}(r,t) = \rho_s\,\frac{r_s}{r}\left[1 - x\,\frac{2r_k}{9r}\Big(1-\big(1-r/r_k\big)_+^{9/2}\Big)\right]\,,
\end{align}
where $x = 1 - e^{-\Gamma t}$ is the fraction of particles that have decayed and $r_k$ is the radius at which the depth of the potential relative to the center equals the kick energy, i.e., $\Phi(r_k) - \Phi(0) = \frac12 v_{\rm kick}^2$

\begin{figure}
    \centering
    \begin{subfigure}{.24\textwidth}
        \includegraphics[width=\linewidth]{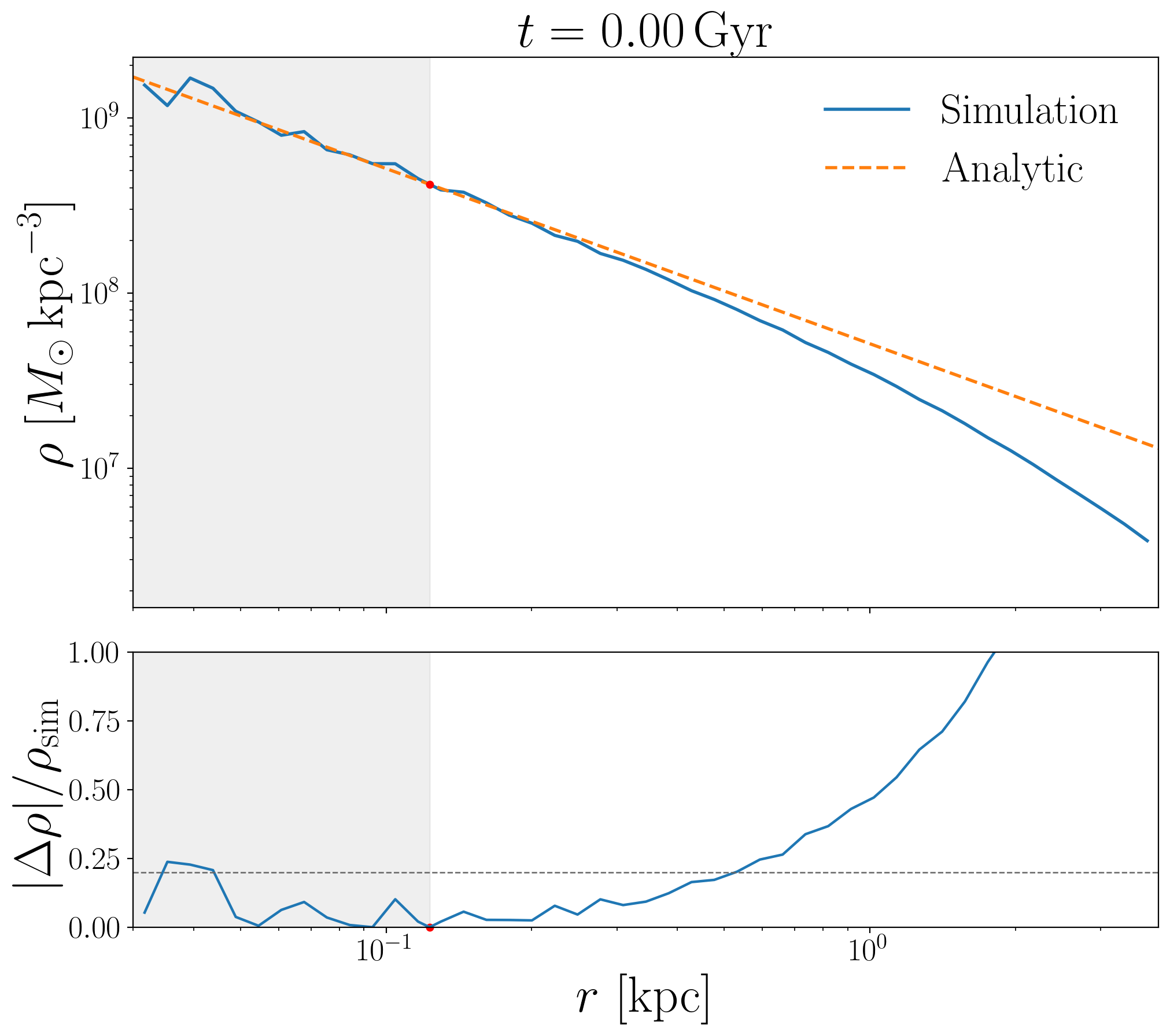}
    \end{subfigure}
    \hfill
    \begin{subfigure}{.24\textwidth}
        \includegraphics[width=\linewidth]{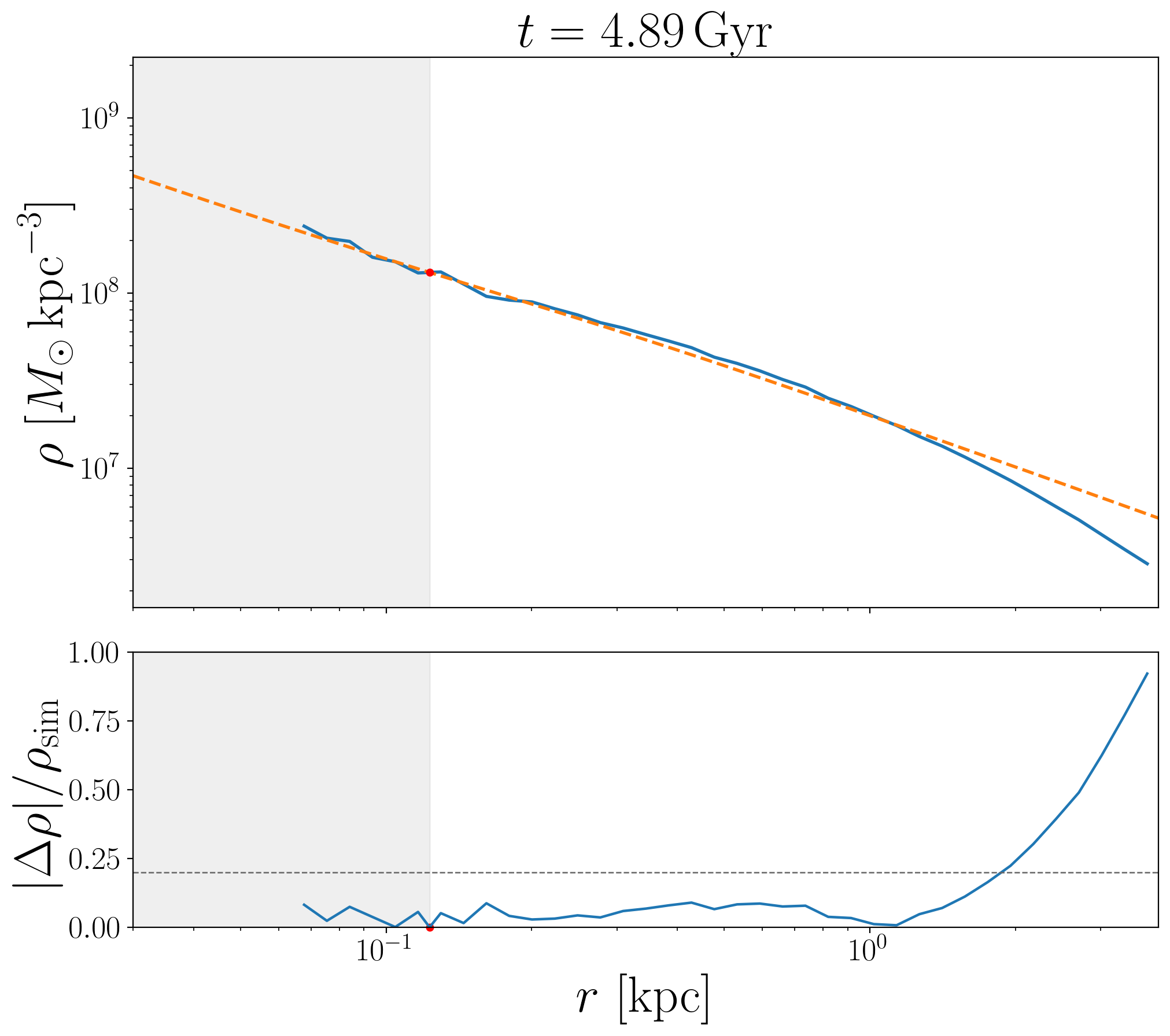}
    \end{subfigure}
    \hfill
    \begin{subfigure}{.24\textwidth}
        \includegraphics[width=\linewidth]{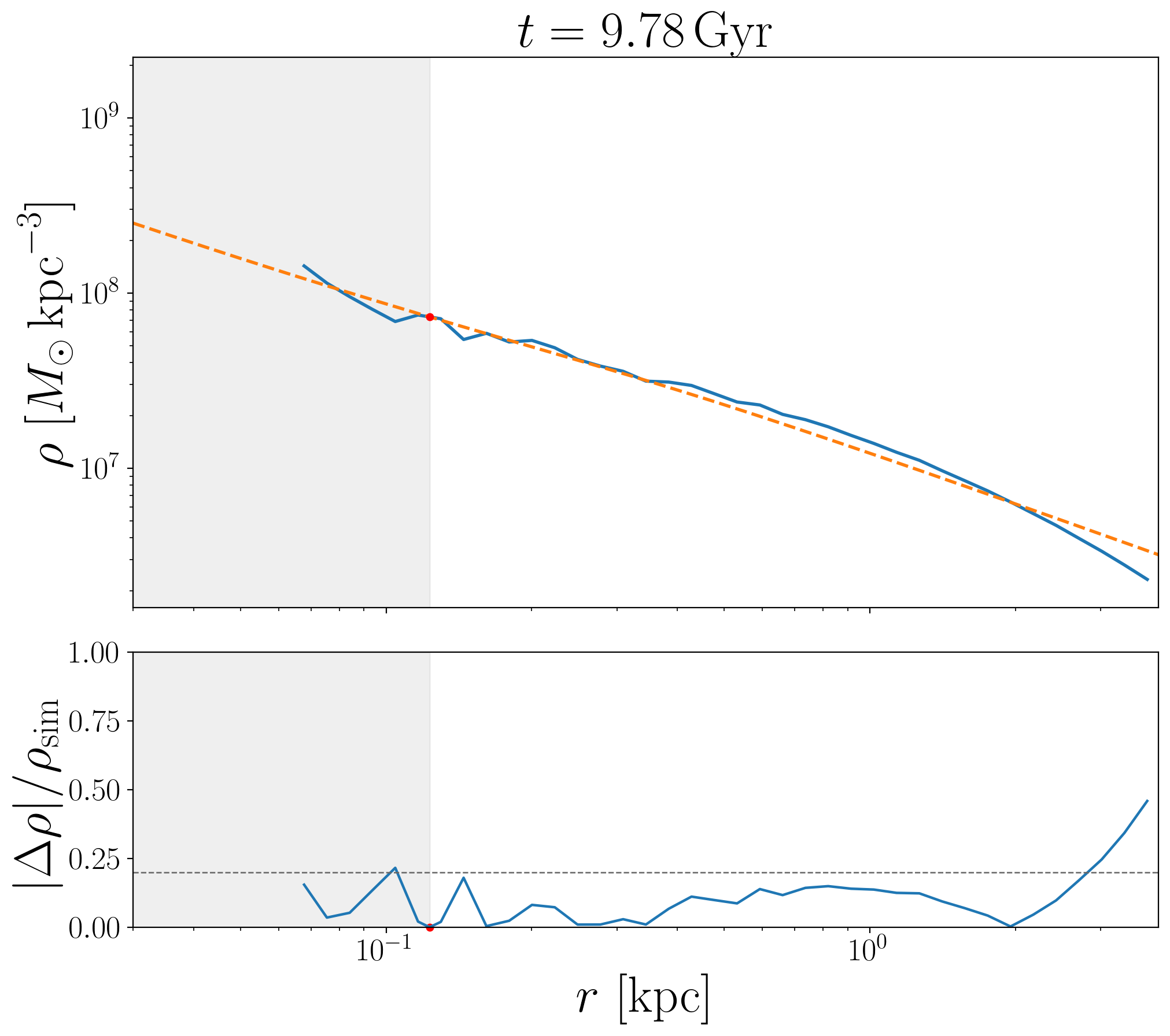}
    \end{subfigure}
    \hfill
    \begin{subfigure}{.24\textwidth}
        \includegraphics[width=\linewidth]{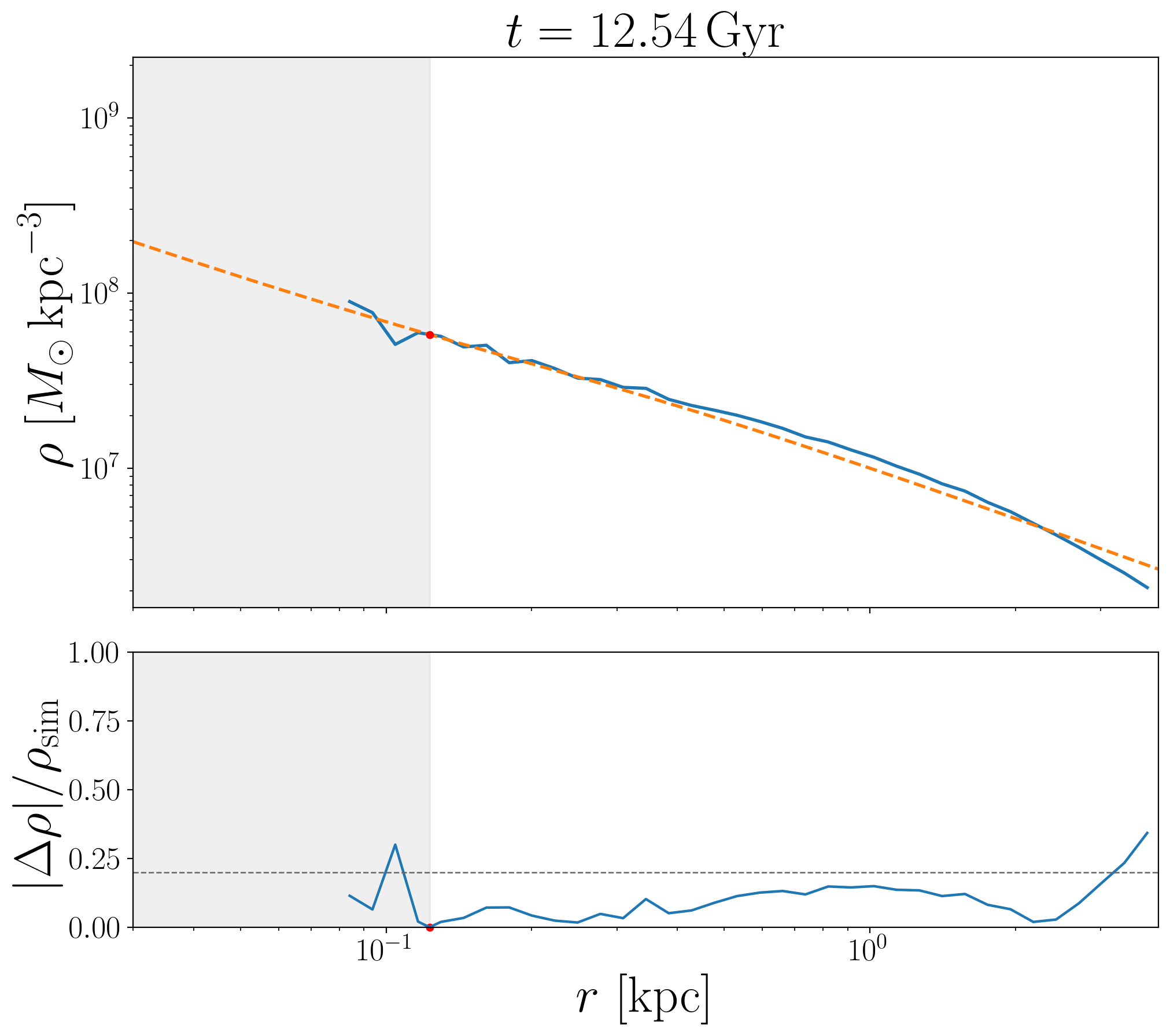}
    \end{subfigure}
    \caption{Comparison between the simulated output and the analytic estimate \eqref{eq:rhofixedPhi} for the NGC 2366 dwarf galaxy with $(v_{\rm kick,0},\tau_0)=(40\,\mathrm{km/s},48\,\mathrm{Gyr})$ at various times. The gray region $(r<3\epsilon)$ is a conservative estimate of where the gravitational softening and numerical resolution may affect the density profile. The analytic estimate is re-scaled to match with simulation profile at $3\epsilon$, where the matched point is highlighted by a solid red dot. The horizontal dashed line in the bottom panels indicate the $20\%$ maximum discrepancy between the analytic estimate and the simulated output in $r\ll r_s$ regions.}
    \label{fig:AnalyticEstimate}
\end{figure}

\section{Simplification of the kernel $K(E',E)$}
\label{app:kernel}
In appendix~\ref{app:coreFormation}, we rewrote the Boltzmann equations for our system in terms of energy distributions $N_s$. The collision term in the daughter evolution equation involved integrating the parent distribution against the kernel:
\begin{align}
    K(E',E) = \frac{1}{g(E')}\int d^6w\int\frac{d\Omega_n}{4\pi} \delta\big(E - E(w,t)\big)\delta\left(E' - \frac12|\mathbf v - v_{\rm kick}\hat n|^2 - \Phi(r,t)\right)\,.
\end{align}
In this appendix, we simplify this kernel by performing the integrals over the $\delta$-functions. 

Let us start by considering the angular integrals over $\hat r$, $\hat v$ and $\hat n$. The only directional dependence is from $|\mathbf v-v_{\rm kick} \hat n|^2$. For this we can orient the axes such that $\mathbf v$ lies along the $z$-axis of $\hat n$ so that $\mathbf v \cdot \hat n=|\mathbf v|\cos\theta_n \equiv |\mathbf v| \mu$. All the directional dependence is in $\mu$. The remaining integrals are trivial to perform: we get two factors of $4\pi$ from the angular integrals for position and velocity and a factor of $2\pi$ from integrating over $\phi_n$. This gives:
\begin{align}
    K(E',E) &= \frac{8\pi^2}{g(E')}\int r^2 dr v^2 dv\int_{-1}^1 d\mu\;\delta\left(E - \frac12 v^2 -\Phi\right)\delta\left(E' -\frac12 v^2 - \frac12 v_{\rm kick}^2 + v v_{\rm kick} \mu - \Phi(r,t)\right) \\
    &= \frac{8\pi^2}{g(E')}\int r^2 dr v^2 dv\int_{-1}^1 d\mu\;\frac{\delta(v-\sqrt{2(E-\Phi)})}{\sqrt{2(E-\Phi)}}\delta\left(E' -\frac12 v^2 - \frac12 v_{\rm kick}^2 + v v_{\rm kick} \mu - \Phi(r,t)\right) \\
    &= \frac{8\pi^2}{g(E')}\int r^2 dr \int_{-1}^1 d\mu\;\sqrt{2(E-\Phi)}\delta\left(E' - E  - \frac12 v_{\rm kick}^2 + \sqrt{2(E-\Phi)} v_{\rm kick} \mu \right) \\
    &= \frac{8\pi^2}{g(E') v_{\rm kick}}\int r^2 dr \; \Theta\left(v_{\rm kick} \sqrt{2(E-\Phi)} - |E-E' + \frac12 v_{\rm kick}^2|\right)\,,
\end{align}
where we have also performed the $v$ and $\mu$ integrals using the $\delta$-functions. To simplify further, we look at the condition imposed by the $\Theta$ function. Intuitively, this condition determines whether a kick of magnitude $v_{\rm kick}$ (along a random direction) can turn a parent of energy $E'$ to a daughter of energy $E$. It can be recast as a condition on the radius as follows: 
\begin{align}
    \Phi \leq E - \frac{1}{2v_{\rm kick}^2}\left(E - E' +\frac12 v_{\rm kick}^2\right)^2 
    = \frac{E+E'}{2} - \frac{(E-E')^2}{2v_{\rm kick}^2} - \frac{v_{\rm kick}^2}{8}\,.
\end{align}
Since the potential is an increasing function of $r$, this condition defines a radius $r_*$ for which:
\begin{align}
    \Phi(r_*) = \Phi_* \equiv \frac{E+E'}{2} - \frac{(E-E')^2}{2v_{\rm kick}^2} - \frac{v_{\rm kick}^2}{8}\,.
\end{align}
In particular, if $\Phi_* < \Phi(0)$, then $r_* = 0$ and the integral vanishes. In general, the radial integral evaluates to $r_*^3/3$ giving the result:
\begin{align}
    K(E',E) = \frac{8\pi^2r_*^3}{3g(E') v_{\rm kick}}\,.
\end{align}

\section{Rotation curves of dwarf galaxies in LITTLE THINGS}
\label{app:rotationCurves}

\begin{figure}
    \centering
    \includegraphics[width=\linewidth]{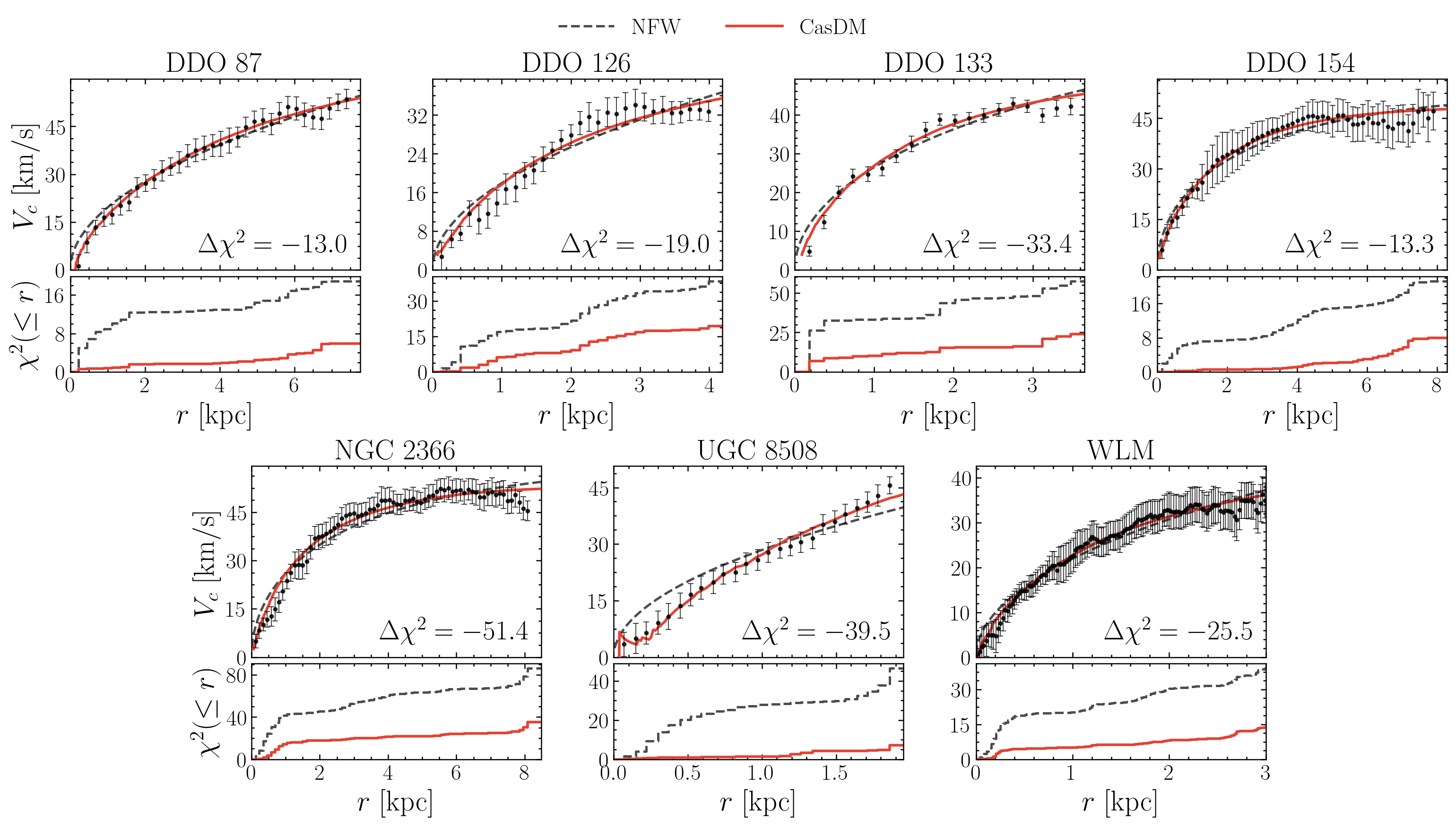}
    \caption{The rotation curves of the best-fit NFW profiles and the best-fit CasDM profiles at $\tau_0/t_0=7/2$ and $v_{\rm kick,0}=60\,\mathrm{km/s}$.}
    \label{fig:LITTLE THINGS}
\end{figure}

In this appendix, we present the simulated results of CasDM at its sampled minimum $(v_{\rm kick,0},\tau_0/t_0)=(60\,\mathrm{km/s}\,, 7/2)$. The best-fit CasDM rotation curves are plotted alongside the best-fit NFW profiles in figure~\ref{fig:LITTLE THINGS} for the relevant 7 dwarf galaxies within the LITTLE THINGS catalog. Additionally, the best-fit NFW parameters to data are shown in table~\ref{tab:dwarf} where the breakdown of the $\Delta\chi^2$ for each of the 7 dwarf galaxies are shown. For WLM, we have restricted the range of fitting to $r\leq 3\,\mathrm{kpc}$, beyond which the observed rotation curve exhibits a sharp fall off.

\begin{figure}[!tp]
    \centering
    \includegraphics[width=\linewidth]{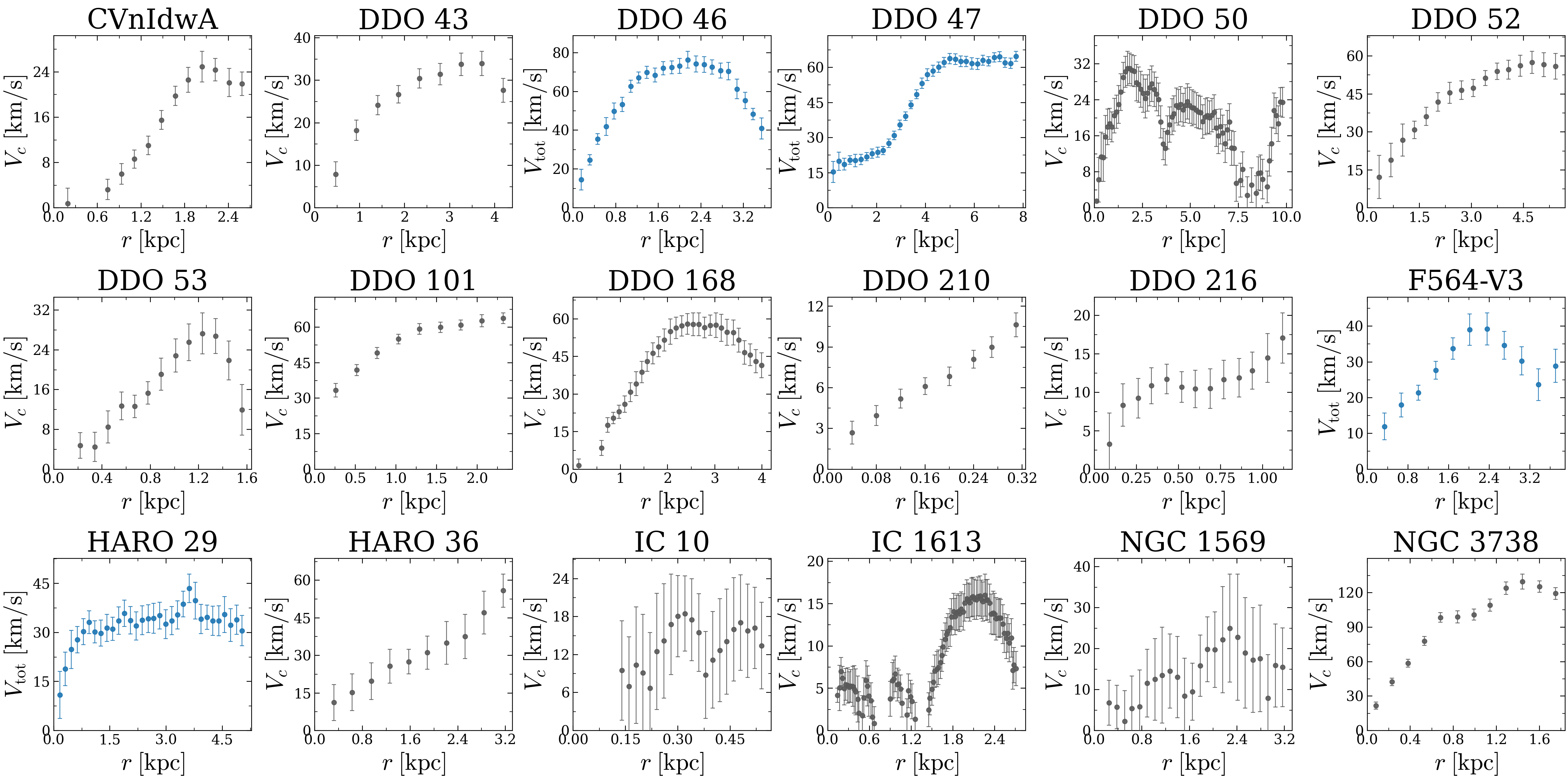}
    \caption{The rotation curves of the remaining 18 dwarf galaxies we exclude in the present analysis. The black data points indicate the DM-only rotation curves, while the blue data points indicate the total rotation curves where no DM-only rotation curve is available.}
    \label{fig:exclude}
\end{figure}

We also display the observed rotation curves of the remaining 18 dwarf galaxies not used in the present analysis in figure~\ref{fig:exclude}, where their exclusions are discussed in section~\ref{sec:DataFitting}. Additionally, we do not present the rotation curve of DDO 70 as the reported observed rotation velocity coincides with the model predicted values in the data publicly available on \href{https://vizier.cfa.harvard.edu/viz-bin/VizieR-3?-source=J/AJ/149/180/rotdm}{VizieR}. This is the case only for DDO 70 so we suspect there is a bug in the table. In particular, aside from the elaborated DDO 43, DDO 52, Haro 36, and DDO 216 in the main text, the other 15 dwarf galaxies fall into the following categories
\begin{itemize}
    \item no DM-only rotation curves (4): DDO 46, DDO 47, F564-V3, HARO 29;
    \item data that is too noisy to be consistent with an NFW profile or any small deviation from NFW (7): CVnIDwA, DDO 50, DDO 53, DDO 168, IC 10, IC 1613, NGC 1569;
    \item sparse data (within the core radius) (4): DDO 70, DDO 101, DDO 210, NGC 3738.
\end{itemize}

\begin{table*}[!tp]
    \centering
    \renewcommand{\arraystretch}{1.5} 
    \begin{tabularx}{0.95\textwidth}{c <{\hspace{.2cm}}| Y | Y | Y | Y | Y | Y | Y | Y  Y }
    \hline\hline
        \multirow{3}{*}{Galaxy ID} & \multicolumn{4}{c|}{NFW best-fit parameters} & \multicolumn{3}{c|}{CasDM best-fit parameters} & \multicolumn{2}{c}{\multirow{3}{*}{$\Delta\chi^2_{\mathrm{CasDM}-\mathrm{CDM}}$}}\\
        \cline{2-8}
        & \multirow{2}{*}{$\log(\frac{M_{200}}{M_{\odot}})$} & $V_{200}$ & \multirow{2}{*}{$c$} & \multirow{2}{*}{$\chi^2$} & \multirow{2}{*}{$\log(\frac{M_{200}}{M_{\odot}})$} & \multirow{2}{*}{$c$} & \multirow{2}{*}{$\chi^2$} & & \\ [-0.4em]
        & & $[\mathrm{km/s}]$ &  &  &  & & & & \\
        \hline
        DDO 87 & 13.74 & 549.35 & 0 & 18.9 & 11.1 & 8.5 & 5.9 & \multicolumn{2}{c}{$-13.0$} \\
        \arrayrulecolor{gray!50}\hline
        \arrayrulecolor{black}
        DDO 126 & 13.51 & 459.58 & 0 & 38.4 & 10.6 & 16.2 & 19.4 & \multicolumn{2}{c}{$-19.0$} \\
        \arrayrulecolor{gray!50}\hline
        \arrayrulecolor{black}
        DDO 133 & 11.10 & 72.26 & 5.53 & 57.5 & 10.5 & 23.4 & 24.0 & \multicolumn{2}{c}{$-33.4$} \\
        \arrayrulecolor{gray!50}\hline
        \arrayrulecolor{black}
        DDO 154 & 10.54 & 47.06 & 7.10 & 21.3 & 10.5 & 20.9 & 7.9 & \multicolumn{2}{c}{$-13.3$} \\
        \arrayrulecolor{gray!50}\hline
        \arrayrulecolor{black}
        NGC 2366 & 10.71 & 53.74 & 6.98 & 86.5 & 10.6 & 20.4 & 35.1 & \multicolumn{2}{c}{$-51.4$} \\
        \arrayrulecolor{gray!50}\hline
        \arrayrulecolor{black}
        UGC 8508 & 14.71 & 1155.00 & 0 & 46.6 & 11.7 & 7.9 & 7.0 & \multicolumn{2}{c}{$-39.5$} \\
        \arrayrulecolor{gray!50}\hline
        \arrayrulecolor{black}
        WLM & 11.72 & 116.09 & 2.60 & 39.1 & 10.5 & 21.9 & 13.6 & \multicolumn{2}{c}{$-25.5$} \\
        \hline
        Total & --- & --- & --- & --- & --- & --- & --- & \multicolumn{2}{c}{$-195.1$}\\
        \hline
    \end{tabularx}
    \caption{Comparison between the best-fit NFW profiles and CasDM profiles using DM-only rotation curves from the LITTLE THINGS database. Here, the $\chi^2$ of CasDM is evaluated at $(v_{\rm kick,0},\tau_0/t_0)=(60\,\mathrm{km/s},7/2)$.}
    \label{tab:dwarf}
\end{table*}

\end{document}